\documentclass[lettersize,journal]{IEEEtran}
\usepackage[english]{babel}
\usepackage{float}
\usepackage{amsfonts}
\usepackage{amssymb}
\usepackage{amsthm}
\usepackage{booktabs}
\usepackage{amsmath}
\usepackage{amsmath}

\newtheorem{lemma}{Lemma}
\newtheorem{assumption}{Assumption}
\newtheorem{remark}{Remark}
\usepackage{graphicx}
\usepackage{subfigure}
\usepackage{amssymb}
\usepackage{amsmath}
\usepackage{amssymb}
\usepackage{amsfonts} 
\usepackage{amsthm}
\usepackage{amsfonts}
\usepackage{algorithm}
\usepackage{algorithmic}
\usepackage{graphicx}

\usepackage{braket}
\usepackage{booktabs}
\usepackage{bm}
\usepackage{bbm}

\usepackage{caption}
\usepackage{CJK}
\usepackage{color}
\usepackage{multirow} 
\usepackage{makecell} 

\makeatletter
\newcommand{\blue}[1]{{\color{black}{#1}}}
\newcommand{\iotj}[1]{{\color{black}{#1}}}
\newcommand{\red}[1]{{\color{black}{#1}}}

\newcommand{\riotj}[1]{{\color{black}{#1}}}
\newcommand{\fuhaoiotj}[1]{{\color{black}{#1}}}
\newcommand{\iotjmr}[1]{{\color{black}{#1}}}

\makeatother

\usepackage{cases}
\usepackage{cite}

\usepackage{epsf}
\usepackage{epsfig}

\usepackage{graphicx}
\usepackage{gensymb}

\usepackage{indentfirst}

\usepackage{multirow}
\usepackage{makecell}

\usepackage{subfigure}
\usepackage{setspace}

\usepackage{textcomp}

\usepackage{url}
\usepackage[justification=centering]{caption}

\allowdisplaybreaks

\title{Performance Analysis of Space-Air-Ground Integrated MEC Networks}
\author{

\IEEEauthorblockN{Chunyi Ma$^{1,2}$,  
                    Jiajie Xu$^{3}$, ~\IEEEmembership{Member,~IEEE,}
                   Jianhua Yang$^{2}$,
                   Mustafa A. Kishk$^{4}$, ~\IEEEmembership{Member,~IEEE}
}
\thanks{
\IEEEauthorblockA{$^{1}$ School of Computer Science and Technology, Xi’an
University of Posts and Telecommunications, Xi’an 710121, China},
\IEEEauthorblockA{$^{2}$ School of Automation, Northwestern Polytechnical University, Xi'an 710129, China},
\IEEEauthorblockA{$^{3}$ Computer, Electrical, and Mathematical Science and Engineering Division, King Abdullah University of Science and Technology, Thuwal, Saudi Arabia},
\IEEEauthorblockA{$^{4}$  Department of Electronic Engineering, Maynooth University, Maynooth, Ireland},
(e-mail: machunyi@mail.nwpu.edu.cn, jiajie.xu.1@kaust.edu.sa, yangjianhua@nwpu.edu.cn, mustafa.kishk@mu.ie.).
}	
}

\begin{document}
\graphicspath{figure/}
\maketitle

\begin{abstract}
In the Internet of Things (IoT) era, the Space-Air-Ground Integrated Network (SAGIN) extends the Mobile Edge Computing (MEC) service coverage to address geographical constraints, enabling seamless and reliable services for user equipment (UE)  in remote and maritime areas. This work investigates \blue{a} multi-tier heterogeneous Space-Air-Ground Integrated MEC (SAGI-MEC) network, which \iotj{provides computing services} for widely distributed UEs through the collaboration among Low Earth Orbit (LEO) satellites, High Altitude Platforms, and Uncrewed Aerial Vehicles. We establish \blue{an analytically tractable} framework for the SAGI-MEC network using Stochastic Geometry (SG) and queuing theory. \iotj{Firstly, considering the randomness and heterogeneity of node distributions, we model the multi-tier heterogeneous network nodes using SG. We then derive the uplink and downlink coverage probabilities for edge nodes, and the association probabilities of UEs selecting edge nodes for task offloading. Subsequently, accounting for the diversity of task and service types and different storage and computing capabilities of edge servers, the queuing models are developed to characterize the task execution process. On this basis, the analytical expression for the average delay of SAGI-MEC networks is derived.} Monte Carlo simulations validate the correctness of analytical results. \iotj{The results reveal that proper deployment of edge nodes can improve the delay performance of SAGI-MEC networks. Notably, the impact of network parameters on average delay varies with task size. This work provides valuable insights for the design and practical deployment of low-latency SAGI-MEC networks.}

\end{abstract}

\section{Introduction}\label{introduction}
\iotjmr{\red{With the development of Internet of Things (IoT) technologies and the increasing number of user equipment (UE) accessing through IoT}, Sixth Generation (6G) networks are envisioned to provide not only wireless connectivity but also computing and intelligent services \cite{recommendation2023framework,lin2021supporting,he2024direct}.} In forthcoming 6G communication systems, the Space-Air-Ground Integrated Network (SAGIN) is anticipated to be indispensable for enhancing communication coverage, ensuring service continuity, and supporting emergency communications. \riotj{Meanwhile, driven by the growing demands for space computing and space data centers,}\iotj{  the computing capability of SAGIN, in addition to its communication capability, is recognized as a key attribute of 6G networks \cite{qin2024collaborative}.} In the SAGIN architecture, \blue{Low Earth Orbit (LEO)} satellites (SATs) play a vital role in global broadband access and low latency owing to their proximity to the Earth, compared to Medium Earth Orbit (MEO) and Geostationary Earth Orbit (GEO) SATs \cite{ruibo2025modeling, 10599330}. High Altitude Platforms (HAPs), operating in the stratosphere, offer weaker coverage than LEO SATs but provide a strong complement by being closer to the UE. While Uncrewed Aerial Vehicles (UAVs) have limited coverage capability, they enable flexible wireless access and data transmission \cite{jeong2017mobile,goudarzi2023uav}. \iotj{SAGIN integrates the advantages of different tiers and is expected to provide UEs with broader coverage and flexible end-to-end task services \cite{xiao2024space,liu2018space}. With the advancement of space network technology, space terminals can be equipped with computing servers to support on-orbit computing services \cite{bhattacherjee2020orbit,yoo2024cache}.} The SAGIN architecture can not only provide stronger computing and storage support for mobile edge computing (MEC) but also ensure service continuity when terrestrial MEC servers malfunction or are unavailable. With the rapid development of IoT technology, an increasing number of latency-sensitive computing tasks have emerged. Delay performance has become an important indicator for evaluating the performance of MEC networks. Investigating the delay performance of the Space-Air-Ground Integrated MEC (SAGI-MEC) network is of great significance for network deployment and expansion. However, the SAGI-MEC network involves multiple tiers with distinct characteristics, which increases the difficulty of modeling and performance analysis. Stochastic Geometry (SG), as a powerful tool for characterizing system performance, is accurate and effective in modeling the spatial distribution of network nodes. By leveraging SG tools, tractable expressions of performance metrics can be derived, thereby revealing the impact of key network parameters on performance. However, \riotj{to the best of our knowledge,} utilizing SG tools to characterize and analyze the average delay performance in SAGI-MEC networks remains largely underexplored, which is the primary research motivation of this paper.





\vspace{-2pt} 
\subsection{Related Work}
\vspace{-2pt} 
In this section, we introduce the literature related to this work and provide a brief summary of the two main research directions.
\subsubsection{Research on SAGIN-Related MEC Networks} Recently, some studies have begun to explore SAGIN-related MEC networks. In \cite{yoo2024cache}, the authors investigated an MEC network integrating UAV and LEO satellite edge servers applied for extended reality-enabled IoT applications, and a combination of \blue{three different optimization} methods was adopted to jointly optimize the trajectory of UAVs, resource allocation, and offloading decisions. In \cite{zhang2024quantum}, the authors studied the multi-access edge computing network of the \blue{SAGIN}, which considers the collaboration among LEO SATs, HAPs, and terrestrial base stations. \blue{They proposed an algorithm to} optimize resource allocation and task offloading, minimizing service delay subject to energy constraints. In \cite{jia2021toward}, the authors studied the SAGIN with HAPs and LEO SATs and proposed an algorithm based on Benders decomposition to maximize the total received data at the ground data center. In \cite{qin2024collaborative}, the authors studied the edge computing network integrating SATs and UAVs, proposed a \blue{space-air-ground edge computing network}, and optimized the average delay of the system by jointly optimizing task offloading, the allocation of communication and computation caching resources, and routing. \iotjmr{In \cite{gong2024multi}, the authors addressed the dynamic resource management problem in satellite-ground twin networks. They proposed an LST-MMFL method to jointly optimize communication, computing, energy, and digital twin control resources, thereby reducing system energy consumption and privacy overhead while improving network control performance. In \cite{gong2025multi}, the authors investigated computation offloading and resource management in multi-modal and multi-task satellite-ground integrated networks. They proposed several multi-modal learning methods to jointly optimize task offloading ratios, computation frequency, and transmission power, thereby improving data transmission and task processing performance. In \cite{lin2022refracting}, the authors proposed an alternating optimization scheme to address the joint beamforming design and optimization problem in RIS-aided hybrid satellite-terrestrial relay networks. The proposed scheme minimizes the total transmit power of the satellite and base station while satisfying the users' rate requirements. In \cite{feng2026towards}, the authors investigated a multi-RIS-assisted orthogonal time frequency space downlink transmission system for SAGIN. They proposed an enhanced actor-critic deep reinforcement learning framework to improve the sum secrecy rate of the system.} Collectively, the above studies indicate the importance and potential of SAGIN in MEC networks, \iotj{mainly focusing on \red{algorithmic} research related to task offloading and resource management to optimize the delay performance of SAGIN-based MEC networks. Notably, these studies typically assume that wireless links between UEs and edge nodes are always available, overlooking wireless access connectivity. In practice, UEs can only achieve reliable computation offloading within the coverage of edge nodes \cite{ko2018wireless}.} \iotj{Furthermore, existing research has not yet provided tractable analytical performance expressions to fully explore the specific impact of SAGIN’s multi-tier heterogeneous deployment on MEC network delay performance. Since network deployment directly affects the communication and computing performance of MEC networks, and in some cases, the optimization algorithms may need to be redesigned if the network parameters change, it is necessary to develop a tractable framework for delay performance analysis of SAGI-MEC networks.} 

\subsubsection{MEC Network Analysis Based on SG} SG is a powerful mathematical tool, especially suitable for modeling, analyzing, and designing wireless networks. \iotj{Modeling the locations of network nodes as specific point processes not only makes the analysis of network performance tractable, but also deepens the understanding of the network system and offers key constructive insights for tapping the network's full potential.} In \cite{gu2021modeling}, the authors used Poisson point processes (PPPs) and Poisson cluster processes (PCPs) to model the large-scale terrestrial MEC network, and analyzed the impact of local computation deployment on the delay performance. In \cite{ko2018wireless}, the authors focused on the delay performance of terrestrial MEC networks and used SG to derive the scaling laws of network workload parameters and network resource parameters on delay. In \cite{zhang2021computation}, the authors \iotj{used PPPs to model integrated-access and backhaul (IAB)-enabled MEC networks} and analyzed the specific impact of IAB on the delay performance. \iotj{In \cite{park2020mobile}, the authors used PPPs to model the multi-tier node locations in MEC-enabled heterogeneous terrestrial networks, derived an approximate expression for the successful edge computing probability (SECP), and analyzed the impact of network parameters on SECP.} In \cite{ma2025stochastic}, the authors used SG to study LEO SAT-assisted MEC networks for the first time \iotj{and modeled SAT edge nodes as a Binomial point process (BPP) as well as derived a tractable expression for the average delay}, revealing the key impact of deploying LEO SATs on the delay performance of MEC networks. The above works illustrate the feasibility and effectiveness of SG in the modeling and delay performance analysis of MEC networks. \riotj{However, \cite{gu2021modeling,ko2018wireless,zhang2021computation,park2020mobile} focus on terrestrial MEC networks \iotjmr{and do not consider heterogeneous space and air nodes with spatial distributions different from those of terrestrial nodes. Although our previous work \cite{ma2025stochastic} investigates a two-tier satellite-terrestrial MEC network, it is limited to a two-tier satellite-terrestrial architecture and does not consider the more complex multi-tier heterogeneous SAGI-MEC architecture, where LEO satellites, HAPs, and UAVs jointly provide edge computing services for UEs. The performance analysis of such a multi-tier SAGI-MEC network is more challenging and cannot be treated as a straightforward extension of existing stochastic MEC models, because it needs to jointly account for the heterogeneity of multi-tier nodes in terms of spatial distribution, channel characteristics, coverage capability, and computing capability.} To quantify the delay performance, it is also necessary to incorporate wireless access reliability, association mechanisms, and queuing processes of multi-tier heterogeneous edge nodes within a unified framework. In addition, the interference introduced by the close proximity between UAVs and UEs further increases the complexity of delay performance analysis in multi-tier SAGI-MEC networks. Although SG provides a powerful analytical tool, the theoretical relationship between multi-tier SAGIN spatial deployment and MEC delay performance remains insufficiently characterized.}


\vspace{-2pt} 
\subsection{Contribution}
\vspace{-2pt} 
Based on the above considerations, \iotj{we model and analyze large-scale multi-tier heterogeneous SAGI-MEC networks.} The main contributions of this paper are as follows.

\begin{itemize}
\item \iotj{We develop a
tractable analytical framework for delay analysis using SG and queuing theory, incorporating the wireless communication and computing characteristics of LEO SATs, HAPs, and UAVs. Furthermore, we derive a tractable expression for the average delay, which establishes the mapping between network structure parameters and the delay performance.} To the best of our knowledge, this is the first study that uses SG tools to investigate the delay performance of SAGI-MEC networks for serving UEs.

\item \iotj{Considering that task transmission is affected by wireless access reliability, which varies across different edge tiers, we derive the uplink and downlink coverage probabilities for each tier using SG. We also establish the association strategy and derive the corresponding association probabilities, \riotj{which serve as a mathematical bridge between wireless access and computation offloading and enable their joint modeling within a unified delay analysis framework. This allows the wireless access reliability of different edge tiers to be incorporated as an intermediate factor in the delay analysis, enabling the delay performance to reflect the impact of wireless access conditions.}}

\item \blue{Considering the diversity of tasks and services, as well as the computing capacity constraints of edge nodes, we develop the service and computation model for the SAGI-MEC network} \riotj{and analyze the task execution process using queuing theory. Furthermore, we derive the uplink and downlink transmission times, the uplink and downlink propagation delays, and the response time for different tasks, thereby obtaining the average delay expression for the overall process of task uploading, computation processing, and result feedback.} 


\item The correctness of the analytical result is validated through Monte Carlo simulations. Furthermore, we analyze the specific impacts of task size, number of SATs, SAT altitude, HAP altitude, UE density, and environmental conditions on average delay. The results reveal that the deployment of multi-tier edge nodes can improve delay performance. Notably, the impacts of network parameters on delay performance vary under different task size scenarios. The analytical results can provide useful insights for the practical deployment of SAGI-MEC networks.
\end{itemize}

The rest of this paper is organized as follows. Section~\ref{section system model} introduces the system model of SAGI-MEC networks. Section~\ref{coverage probability} derives tractable equations for the coverage probability and association probability. Section~\ref{average delay} further \iotj{derives the analytical expression of the average delay.} Section~\ref{numerical analysis and simulation} shows the numerical and simulation results and provides several useful insights by analyzing and discussing the delay performance. Section~\ref{conclusion} \blue{draws final} conclusions.


\section{System model}\label{section system model}
\begin{figure}[h]
   \centering
   \includegraphics[width=0.48\textwidth]{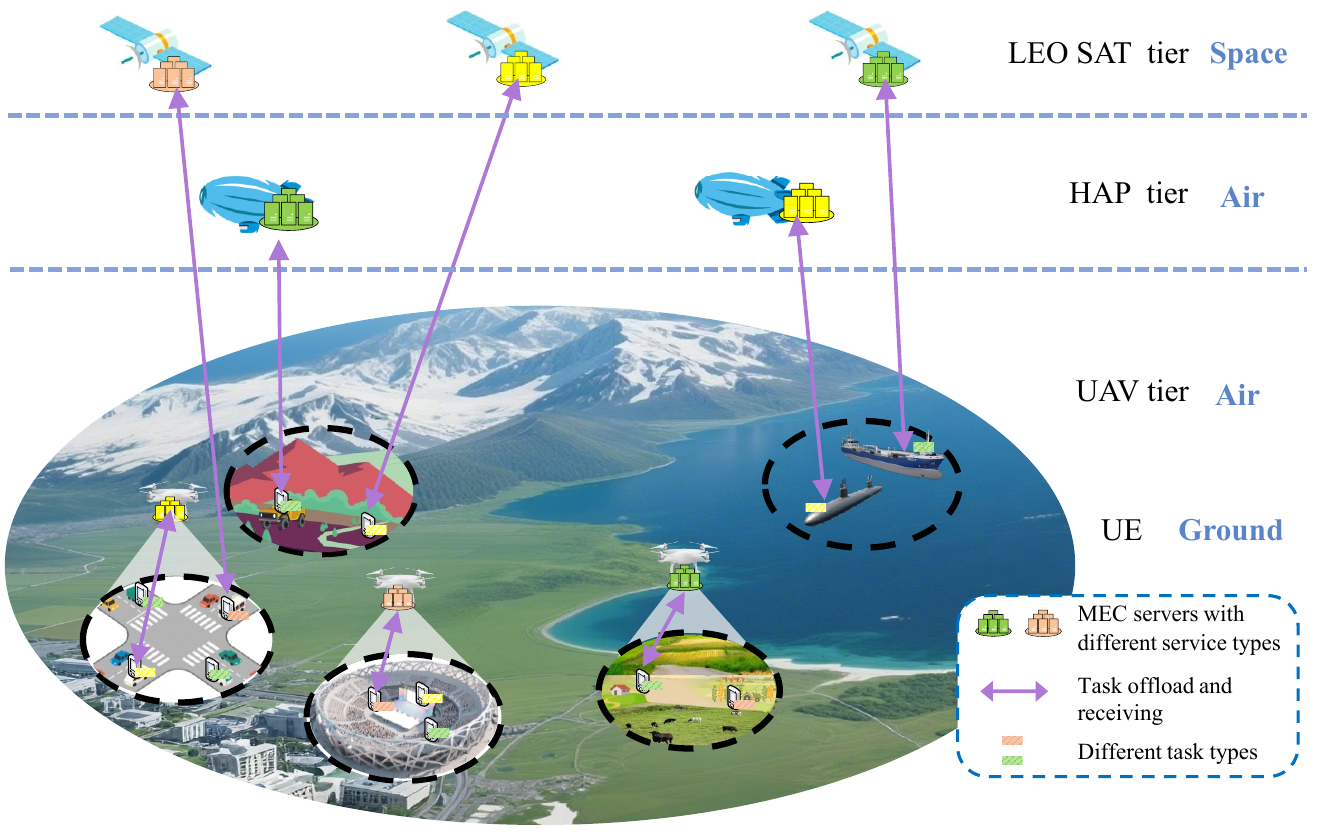}
   \caption{Illustration of the system model.}
   \label{system model}
\end{figure}

\iotj{We consider a SAGI-MEC network, which is composed of LEO SATs, HAPs, UAVs, and UEs, as shown in Fig.~\ref{system model}}. \iotj{LEO SATs, HAPs, and UAVs, serving as multi-tier heterogeneous edge nodes, are equipped with MEC servers to cooperatively provide edge computing services for UEs within their coverage.} In the following, we present the network model, the channel model, the association strategy, and the service and computation model of the SAGI-MEC network. These models are the foundation for analyzing the coverage probability and average delay.


\subsection{Network Model}
We model an integrated space-aerial-terrestrial caching network. \iotj{Given that UEs exhibit spatial clustering in different regions and UAVs are relatively close to UEs, the locations of UAVs and UE clusters are modeled by PCP \cite{qin2023downlink,11029484}}, where UAVs act as parent nodes and UEs act as offspring nodes. Multiple UAVs work together to cover UE clusters, with each UAV \iotj{serving} one UE cluster and deployed above the UE cluster center. We assume that all UAVs hover at the same height, \iotj{denoted as $a_u$}, and that the locations of UAVs follow a 2D PPP distribution $\Phi_{\rm UAV}$ with density $\lambda_{uav}$. The UEs are uniformly distributed within clusters, \blue{and the node distribution of different UE clusters is completely independent.} Each cluster of UEs \blue{follows} a uniform distribution around the cluster center in a disc of radius $\cal R$, \iotj{denoted as $\Phi_{m}$}. The number of UEs is a Poisson random variable, and the density of UEs within each cluster is $\lambda_{ue}$. The spatial distribution of all cluster UEs in the system is denoted by $\Phi_{\rm M}$, with the density approximated as $\lambda_{uav}\lambda_{ue}$. Considering the energy constraints of UAVs, it is assumed that not every UE cluster has a UAV above it, and the probability that a UAV exists above a UE cluster is $\chi_{u}$, so the density of \blue{UAVs} in the system is $\chi_{u}\lambda_{uav}$. The HAPs are randomly distributed in the horizontal plane at the altitude of $a_{h}$ and are modeled by a 2D PPP distribution $\Phi_{\rm HAP}$, with the density $\lambda_{hap}$. \iotj{The locations of LEO SATs are modeled as a BPP on a sphere concentric with the Earth, denoted as $\Phi_{\rm SAT}$. \riotj{This spatial distribution model is used to characterize the long-term statistical deployment of LEO SATs. Therefore, the time-varying orbital motion of individual satellites and the coverage switching caused by satellite transit are not explicitly modeled in the current framework.} The SAT altitude over ground is  $a_s$, and the radius of the sphere over which the satellites are distributed is $r_s = r_e+a_s$. The number of SATs is $N_s$. $\theta_s$ represents the half beamwidth of SAT, and $\theta_c$ is the polar angle corresponding to $\theta_s$, with the Earth's center as the origin. The density of LEO SAT is $\lambda_{sat} = {N_s}/{(4\pi r_s^2)}$.}

\iotj{UEs could offload their tasks to edge nodes (UAV, HAP or SAT nodes), and then receive the processed task through the wireless link. Considering the constraints of channel fading, interference, and the distance between UEs and edge nodes in wireless networks, the wireless channel links for task transmission are not always reliable. That is, the reliability of wireless access between UEs and edge nodes is affected by the coverage performance of edge nodes. In the following section, we establish the downlink and uplink channel models for wireless access, and elaborate on the association strategy for the typical UE to select an edge node tier for task offloading.}



\subsection{Downlink Channel Model}
\iotj{Next, we will model the downlink of different edge tiers. }
\subsubsection{UAV2UE} 
In our network, the UAV is located at the center of the cluster as the parent node. In order to model the UAV to UE channel, we need to consider the Line-of-Sight (LoS) and Non-Line-of-Sight (NLoS) scenarios, whose occurrence probabilities are influenced by the height and density of buildings, the environment, and the elevation angle \cite{al2014modeling, al2014optimal}. The occurrence probability of the LoS link is $P^{\rm UAV}_l(z)$ and the occurrence probability of the NLoS link is $P^{\rm UAV}_n(z)$, where \cite{al2014optimal}
\begin{equation}
{P^{\rm UAV}_l} (z) = \frac{1}{{1 + e_1\exp \left( { - e_2(\frac{{180}}{\pi }{{\tan }^{ - 1}}(\frac{a_{u}}{z}) - e_1)} \right)}},
\label{PL}
\end{equation}
and 
\begin{equation}\label{PN}
P^{\rm UAV}_n (z) =1- {P^{\rm UAV}_l} (z),
\end{equation}
where $e_1$ and $e_2$ are constants that depend on the environment (e.g., suburban, urban, dense urban, and highrise urban), and $z$ is the horizontal distance between the typical UE and the projection of the UAV location on the horizontal plane. 

From the perspective of the typical UE, the PPP of UAVs can be divided into two disjoint PPPs, that is $\Phi_{\rm UAV}\!= \!\Phi_{\rm LUAV}\!\cup\! \Phi_{\rm NUAV}$ and $\Phi_{\rm LUAV}\!\cap\! \Phi_{\rm NUAV}\! = \!\emptyset$, and $\emptyset$ denotes the empty set. $\Phi_{\rm LUAV}$ and $\Phi_{\rm NUAV}$ denote the collections of UAVs that establish LoS and NLoS links with the typical UE, respectively. \blue{When the typical UE establishes a LoS link with the cluster center UAV, the UAV is referred to as the LoS UAV, if a NLoS link is established, the UAV is referred to as the NLoS UAV.} After defining the LoS and NLoS conditions, the channel model can be established.

The received power at the typical UE from the cluster UAV is given by
\begin{align}\label{downlink UAV received signal power}
\begin{cases}
    \rho^{lu2ue} \!=\! {p_{u}}\eta_l (\!\frac{c}{4\pi f_{u}}\!)^{\alpha _{l}}\!R_{l2ue}^{ - {\alpha _{l}}}{G_{l}}, &\!\! \!\!\!\textit{\rm in the case of LoS}\\
    \rho^{nu2ue} \!=\! {p_{u}}{\eta}_n (\!\frac{c}{4\pi f_{u}}\!)^{\alpha_{n}}\!R_{n2ue}^{ - {\alpha_{n}}}{G_{n}}, & \!\!\!\!\!\textit{\rm in the case of NLoS}
\end{cases},
\end{align}
where ${p_{u}}$ is the \blue{transmit power} of the UAV, $c$ refers to the speed of light, $f_u$ is the carrier frequency of the UAV\blue{,} $R_{l2ue}$ and $R_{n2ue}$ are the Euclidean distances between the typical UE and cluster UAV, $R_{u2ue}\!=\{R_{l2ue}, R_{n2ue}\}$, $\eta_l$ and $\eta_n$ are the mean additional \blue{losses}, $\alpha_{l}$ and $\alpha_{n}$ denote the path-loss exponent for LoS and NLoS transmissions, respectively. The LoS and NLoS links experience the Nakagami-$m$ distribution with different scale parameters and shape parameters, given by $(m_l, \frac{1}{m_l})$ and $(m_n, \frac{1}{m_n})$, respectively. The channel fading power gains for LoS and NLoS UAV links are denoted as $G_{Q}$, with $Q=\{l, n\}$, which follow the Gamma distribution with the probability density function given by \cite{meek1987mathematical}
\begin{equation}\label{UAV fading gamma}
{f_{{G_{Q}}}}(g) = \frac{{m_Q^{{m_Q}}{g^{{m_Q} - 1}}}}{{\Gamma ({m_Q})}}{e^{ - {m_Q}g}},
\end{equation}
where $\Gamma ({m_Q})$ is the Gamma function given by $\Gamma ({m_Q}) = \displaystyle\int_0^\infty  {{x^{{m_Q} - 1}}{e^{ - x}}\mathrm{d}x} $.
\subsubsection{HAP2UE}
The received power at the typical UE from the nearest serving HAP is
\begin{equation}
\rho^{h2ue} = {p_{h}} (\frac{c}{4\pi f_{h}})^{\alpha_{h}}R_{h2ue}^{ - {\alpha_{h}}}{{|G_{{h}}|^2}},
\end{equation}
where ${p_{h}}$ is the transmit power of the HAP, $\alpha_{h}$ is the path-loss exponent, $R_{h2ue}$ denotes the Euclidean distance between the serving HAP and the typical UE, $f_h$ is the carrier frequency of HAP. 


The channel fading for HAP is described using the \blue{Shadowed-Rician (SR)} fading, denoted as $G_{h}$, the cumulative distribution function (CDF) of the SR fading power ${|G_{h}|^2}\sim \mathrm{SR}(\Omega_{h}, b_{h}, m_{h})$ is 
\begin{align}
\label{SR fading}
{F_{|G_{h}|^2}}\left( t \right) = & {( {\frac{{2{b_{h}}m_{h}}}{{2{b_{h}}m_{h} + \Omega_{h} }}} )^m}\sum\limits_{z = 0}^\infty \big[\frac{{{{\left( m_{h} \right)}_z}}}{{z!\Gamma \left( {z + 1} \right)}}\nonumber\\
&\times({\frac{\Omega_{h} }{{2{b_{h}}m_{h} + \Omega_{h} }}} )^z   \Upsilon (z + 1,\frac{1}{{2{b_{h}}t}})\big],
\end{align}
where $\Gamma \left( \cdot  \right)$ denotes the Gamma function, $\Upsilon \left( { \cdot , \cdot } \right)$ is the lower incomplete gamma function, ${\left( m_h \right)_z}$ is the Pochhammer symbol, and $\Omega_{h}$, $b_{h}$ and $m_{h}$ are the parameters of the SR fading.

\subsubsection{SAT2UE}
The expression for the received power at the typical UE from the nearest serving SAT in the downlink is
\begin{equation}
\rho^{s2ue} = p_{s}{L_{d}({R_{s2ue}})}{\left| {{G_{s}}} \right|^2},
\end{equation}
where \blue{$p_s$ is the transmit power of the LEO SAT, $L_{d}$ is the distance-dependent path-loss function given by $ {L_{d}({R_{s2ue}})} = {( {\frac{c}{{4\pi {f_s}{R_{s2ue}}}}} )^2}$, $R_{s2ue}$ is the distance between the typical UE and its serving LEO SAT, $f_s$ is the carrier frequency of SAT, $c$ is the speed of light, and the channel fading of SAT follows the SR fading, that is, ${|G_{s}|^2}\sim \mathrm{SR}(\Omega_{s}, b_{s}, m_{s})$. }

\riotj{According to the validated approximation method in \cite{talgatanalysis2024}, the Shadowed-Rician fading power gain ${|G_{H}|^2}\sim \mathrm{SR}\left( {{\Omega_{H}} ,{b_{H}},m_{H}} \right)$, $H \in \{{h},{s} \}$, can be accurately approximated by a Gamma random variable, i.e., ${|G_{H}|^2} \sim \Gamma \left( {{\alpha _{s,H}},{\beta _{s,H}}} \right)$, where ${\alpha _{s,H}}$ and ${\beta _{s,H}}$ are the shape and scale parameters, respectively. The corresponding CDF is given by
\begin{align}\label{SR 1}
{F_{|G_{H}|^2}}\left( t \right) = \frac{1}{{\Gamma \left( {{\alpha _{s,H}}} \right)}}\Upsilon ({\alpha _{s,H}},\frac{t}{{{\beta _{s,H}}}}),
\end{align}
where  ${\alpha _{s,H}} = \frac{{m_{H}{{\left( {2{b_{H}} + \Omega_{H} } \right)}^2}}}{{4m_{H}b_{H}^2 + 4m_{H}{b_{H}}\Omega_{H}  + {\Omega_{H} ^2}}}$ and ${\beta _{s,H}} = \frac{{4m_{H}b_{H}^2 + 4m_H{b_{H}}\Omega_{H}  + {\Omega_{H} ^2}}}{{m_{H}\left( {2{b_{H}} + \Omega_{H} } \right)}}$.

To obtain a tractable form of the coverage probability expression, a tight lower/upper bound for the CDF of the Gamma random variable is used. Specifically, the CDF of the Gamma distribution ${|G_{H}|^2} \sim \Gamma \left( {{\alpha _{s,H}},{\beta _{s,H}}} \right)$ can be tightly bounded as follows \cite{alzer1997some,talgatanalysis2024}
\begin{align}
\label{SR 2}
\setlength\abovedisplayskip{3pt}
 \setlength\belowdisplayskip{3pt}
 \begin{cases}
{F_{|G_{H}|^2}}( t ) \le {(1 - {e^{ - \frac{{\mu_{s,H} t}}{{{\beta _{s,H}}}}}})^{{\alpha _{s,H}}}}, & if \  {\alpha _{s,H}} \le 1\\
{F_{|G_{H}|^2}}(t) > {(1 - {e^{ - \frac{{\mu_{s,H} t}}{{{\beta _{s,H}}}}}})^{{\alpha _{s,H}}}},& if \   {\alpha _{s,H}} > 1
\end{cases},
\end{align}
where $\mu_{s,H}  = {\left( {{\alpha _{s,H}}!} \right)^{ - \frac{1}{{{\alpha _{s,H}}}}}}$.

The accuracy of the Gamma approximation for SR fading has been validated in \cite{talgatanalysis2024}. In this work, the Gamma approximation and the CDF bound are adopted to obtain tractable coverage probability expressions. 
}

\subsection{Association Strategy}
We use the maximum biased average power-based cell association rule \iotj{for task offloading}. The typical UE will choose to  associate with the most powerful server among the nearest HAP, the nearest LEO SAT and the cluster center UAV (LoS UAV or NLoS UAV). The typical UE will choose to connect to a server of tier $k$ if
\begin{align}
&{k} = \mathop {\arg \max }\limits_{\mathcal{K} \in \{ s,h,u\} } \{ P^{ \mathcal{K}2ue}\},
\end{align}
where \iotjmr{ $P^{ \mathcal{K}2ue}$ is the long-term averaged biased received power, $P ^{u2ue} \!=\! p_u\eta _u(\frac{c}{4\pi f_u})^\alpha_uB_uR_{u2ue}^{-\alpha_u}$, $P^{h2ue} = p_h(\frac{c}{4\pi f_h})^\alpha_hB_hR_{h2ue}^{-\alpha_h}$. 
Here, the biased received power is a long-term averaged value, with channel fading averaged out \cite{jo2012heterogeneous}, 
i.e., $\mathbb{E}\left[{\left|G_{s}\right|}^{2}\right]=\mathbb{E}\left[{\left|G_{h}\right|}^{2}\right]=\mathbb{E}\left[G_{l}\right]=\mathbb{E}\left[G_{n}\right]=1$, 
and therefore does not include channel fading.} $B_h$ and $B_s$ are the bias factors of UAV, HAP, and SAT, respectively. \blue{S}ince the typical UE can only connect to the UAV located at the cluster center, ${R_{u2ue}} \!=\! \{ \mathbbm{1}({\rm LoS})R_{l2ue}, \mathbbm{1}({\rm NLoS})R_{n2ue}\}$, $\eta_u \!=\!\{ \mathbbm{1}({\rm LoS})\eta_l, \mathbbm{1}({\rm NLoS})\eta_n\}$, and $\alpha _u\! =\! \{\mathbbm{1}(\rm{LoS})\alpha _l, \mathbbm{1}(\rm{NLoS})\alpha _n\}$. Here, $\mathbbm{1}(\rm LoS)$ and $\mathbbm{1}(\rm NLoS)$ are indicator functions that denote the events that the cluster center UAV is in LoS/NLoS conditions, respectively.


The expression for the association probability ${\cal A}_k$ is shown in \eqref{Ak expression}.

\begin{figure*}
\begin{IEEEeqnarray}{RL}
&\!\!\!\!{\cal A}_k = \nonumber\\
&\!\!\!\!\!\!\begin{cases}\!
\chi_{u}{P^{\rm UAV}_l} (\!\sqrt{R_{l2ue}^2\!-\!a_u^2})\mathbb{P} ({p_{u}}\eta_lB_{u}(\frac{c}{4\pi f_{u}})^{\alpha _{l}}R_{l2ue}^{ - {\alpha _{l}}} >{p_{h}}B_{h}(\frac{c}{4\pi f_{h}})^{\alpha_{h}}R_{h2ue}^{ - {\alpha_{h}}} )\mathbb{P} ({p_{u}}\eta_lB_{u}(\frac{c}{4\pi f_{u}})^{\alpha _{l}}R_{l2ue}^{ - {\alpha _{l}}} >{p_{s}}B_{s}L_{d}(R_{s2ue}) ) \\
\quad\!\!\!+\!\chi_{u}P^{\rm UAV}_n(\!\sqrt{R_{n2ue}^2\!-\!a_u^2})\mathbb{P} ({p_{u}}B_{u}\eta_n(\frac{c}{4\pi f_{u}})^{\alpha_{n}}R_{n2ue}^{ - {\alpha_{n}}} \! >\!{p_{h}}B_{h}(\frac{c}{4\pi f_{h}})^{\alpha_{h}}R_{h2ue}^{ - {\alpha_{h}}} )\\
\quad\!\!\!\times\mathbb{P} ({p_{u}}B_{u}\eta_n(\frac{c}{4\pi f_{u}})^{\alpha_{n}}R_{n2ue}^{ - {\alpha_{n}}}\! >\!{p_{s}}B_{s}L_{d}(R_{s2ue}) ), & \!\!\!\! \!\!\!\!\!\!\!\!\!\!\!\!\!\! \!\!\!\!   k={ u}\\
\!\chi_{u}\mathbb{P} ({p_{h}}B_{h}(\frac{c}{4\pi f_{h}})^{\alpha_{h}}R_{h2ue}^{ - {\alpha_{h}}}\!>\!{p_{s}}B_{s}L_{d}(R_{s2ue}) )\Big[\!P^{\rm UAV}_n(\!\sqrt{R_{n2ue}^2\!-\!a_u^2})\mathbb{P} ({p_{h}}B_{h}(\frac{c}{4\pi f_{h}})^{\alpha_{h}}R_{h2ue}^{ - {\alpha_{h}}}\!\!>\!{p_{u}}B_{u}\eta_n(\frac{c}{4\pi f_{u}})^{\alpha_{n}}R_{n2ue}^{ - {\alpha_{n}}}\!)\! \\
\quad \!\!\!+\!{P^{\rm UAV}_l} (\!\sqrt{R_{l2ue}^2\!-\!a_u^2}) \mathbb{P} ({p_{h}}B_{h}(\frac{c}{4\pi f_{h}})^{\alpha_{h}}R_{h2ue}^{ - {\alpha_{h}}}\!>\!{p_{u}}\eta_lB_{u}(\frac{c}{4\pi f_{u}})^{\alpha _{l}}\!R_{l2ue}^{ - {\alpha _{l}}} \!)\!\Big]\!\\
\quad\!\!\!+(1\!-\!\chi_{u})\mathbb{P} ({p_{h}}B_{h}(\frac{c}{4\pi f_{h}})^{\alpha_{h}}R_{h2ue}^{ - {\alpha_{h}}}>{p_{s}}B_{s}L_{d}(R_{s2ue}) ), &\!\!\!\!\!\!\!\!\!\!\!\!\!\! \!\!\!\! \!\!\!\!    k={ h} \\
\!\chi_{u}\mathbb{P} ({p_{s}}B_{s}L_{d}(R_{s2ue}) >{p_{h}}B_{h}(\frac{c}{4\pi f_{h}})^{\alpha_{h}}R_{h2ue}^{ - {\alpha_{h}}})\Big[{P^{\rm UAV}_l} (\!\sqrt{R_{l2ue}^2\!-\!a_u^2})\mathbb{P} ({p_{s}}B_{s}L_{d}(R_{s2ue}) >{p_{u}}\eta_lB_{u}(\frac{c}{4\pi f_{u}})^{\alpha _{l}}R_{l2ue}^{ - {\alpha _{l}}} ) \\
\quad \!\!\!+\!P^{\rm UAV}_n(\!\sqrt{R_{n2ue}\!-\!a_u^2}) \mathbb{P} ({p_{s}}B_{s}L_{d}(R_{s2ue}) >{p_{u}}B_{u}\eta_n(\frac{c}{4\pi f_{u}})^{\alpha_{n}}R_{n2ue}^{ - {\alpha_{n}}})\Big]\!\\
\quad\!\!\!+(1\!-\!\chi_{u})\mathbb{P} ({p_{s}}B_{s}L_{d}(R_{s2ue}) >{p_{h}}B_{h}(\frac{c}{4\pi f_{h}})^{\alpha_{h}}R_{h2ue}^{ - {\alpha_{h}}}), &\!\!\!\!\!\!\!\!\!\!\!\!\!\!\!\!\!\! \!\!\!\!   k={ s}
\end{cases}\!\!\!.
\label{Ak expression}
\end{IEEEeqnarray}
\hrulefill
\end{figure*}

\subsection{Uplink Channel Model}
\iotj{Next, we introduce the uplink channel models of different edge tiers. }
\subsubsection{UE2UAV}
\riotj{In the UE2UAV uplink, the inversion power control technology is used to compensate for path loss under the limited transmit power of UEs} \cite{elsawy2014stochastic, goldsmith2005wireless}. The transmit power of a UE depends on the established LoS/NLoS link and transmission distance as follows
\begin{align}
\begin{cases}
         p_{ue,l}\!=\!\rho_l R_{ue2u}^{\alpha_{l}\epsilon_l}, & \!\!\text{in the case of LoS}\\
         p_{ue,n}=\rho_n R_{ue2u}^{\alpha_{n}\epsilon_n}, &\!\! \text{in the case of NLoS}
\end{cases},
\end{align}
where $R_{ue2u}$ is the Euclidean distance between the typical UE and the cluster center serving UAV. $\rho_{\{l,n\}}$ is a power control parameter to adjust the received power at the serving UAV, $\epsilon_{\{l,n\}}$ is the compensation factor, and $\alpha_{\{l,n\}}$ denotes the path loss exponents for LoS and NLoS transmissions. If the maximum transmit power is $p_t$, the range of $\epsilon_{\{l,n\}}$ is
\begin{align}\label{maxmin power UAV uplink}
  0\le \epsilon_{\{l,n\}} \le \frac{1}{\alpha_{\{l,n\}}}\log_{\sqrt{{\cal R}^2+a_{u}^2}}(\frac{p_t}{\rho_{\{l,n\}}}),
\end{align}

The received power at the serving UAV from the typical UE is
\begin{align}
\begin{cases}
     \rho ^{ue2lu}=\eta_l\rho_lG_{l}(\frac{c}{4\pi f_{u}})^{\alpha_{l}}R_{ue2u}^{-(1-\epsilon_l)\alpha_{l}}, & \text{ LoS link}\\
    \rho^{ue2nu}=\eta_n\rho_nG_{n}(\frac{c}{4\pi f_{u}})^{\alpha_{n}} R_{ue2u}^{-(1-\epsilon_n)\alpha_{n}}, & \text{NLoS link}
\end{cases},
\end{align}
where $\eta_{\{l,n\}}$ are the mean additional losses, $G_{\{l,n\}}$ are the channel fading power gains for UE to UAV links, which follow Gamma distribution with probability density function shown in \eqref{UAV fading gamma}.

\subsubsection{UE2HAP}
The received power at the serving HAP from the typical UE is
\begin{equation}
\rho ^{ue2h} = {p_{ue}}(\frac{c}{4\pi f_{h}})^{\alpha_{h}}R_{ue2h}^{{\alpha_{h}}}{|G_{h}|^2},
\end{equation}
where $p_{ue}$ is the transmit power of UE, $\alpha_{h}$ is the path-loss exponent, $R_{ue2h}$ is the distance between the typical UE and the serving HAP, and $|G_{h}|^2$ is the channel fading following the SR fading.

\subsubsection{UE2SAT}
The expression for the received power at the serving SAT from the typical UE is

\begin{equation}
    \rho^{ue2s} = p_{ue}{L_{u}(R_{ue2s})}{|{{G_{s}}} |^2},
\end{equation}
where ${L_{u}}$ is the distance-dependent path-loss function in the uplink given by ${L_{u}(R_{ue2s})} = (\frac{c}{4\pi f_sR_{ue2s}})^2$, $R_{ue2s}$ is the distance between the serving SAT and the typical UE,  and $|{{G_{s}}} |^2$ is the channel fading following the SR fading.

%

\subsection{Service and Computation Model}
We consider a set of computation tasks $\{ {{\cal T}_i}| i = 1,2,...,{\cal M} \}$, where ${\cal M}$ denotes the total number of tasks. Each task ${\cal T}_i$ can be represented by a 4-tuple, ${\cal T}_i = ( {{\cal S}_i},{{\cal L}_i},{\cal D}_i^{u},{\cal D}_i^{d} )$, where ${{\cal S}_i}$ is the required service type for executing ${{\cal T}_i}$, ${{\cal L}_i}$ denotes the necessary Central Processing Unit (CPU) cycles to complete ${{\cal T}_i}$, and ${\cal D}_i^u$ as well as ${\cal D}_i^d$ represent the input and output data sizes of ${{\cal T}_i}$, respectively. Typically, as edge servers have limited storage and computing resources, only a small portion of service resources can be cached at each edge server \cite{lai2021cooperatively}. We assume that a typical UE generates a task ${{\cal T}_i}$ with probability $q_i$, and each edge node caches a single service ${{\cal S}_i}$ with probability $q_i$. For clarity, we refer to a SAT caching ${{\cal S}_i}$ as a \blue{$s_i$ tier} SAT, a HAP caching ${{\cal S}_i}$ as a \blue{$h_i$ tier} HAP, and a UAV caching ${{\cal S}_i}$ as a \blue{$u_i$ tier} UAV. Let $F_k$ denote the computing capacity of the $k$-tier \blue{server (where $k$ means either UAV, HAP, or LEO SAT)}, defined as the number of CPU cycles per second. We assume that the computation service process follows a first-in-first-served (FIFO) discipline. HAPs and UAVs are generally in a quasi-stationary state, whereas SATs and UEs are movable. Herein, we focus solely on the transmission and computational performance of the tasks within a certain time slot, consequently, all network nodes can be regarded as static. For a task ${{\cal T}_i}$, the service rate of tier $k$ servers is given by $\mu _k^i = {F_k}/{{\cal L}_i}$. The service time for task ${\cal T}_i$ on tier $k$ servers follows the exponential distribution with $1/\mu _k^i$. We adopt the M/M/1/N queuing model \cite{kleinrock1975queue} to analyze the computation service process for SATs, HAPs, and UAVs, respectively. 


Since we use the cell association strategy based on maximum biased average power, the mean association area of an associated server in the $k$ tier is $\frac{{{\cal A}_k}}{{{\lambda _k}}}, k \in \{s,h,u\}$ \cite{singh2013offloading}. \iotj{Given that all nodes follow the stochastic distribution, the task arrival process follows a Poisson process with a specific arrival rate \cite{ko2018wireless}. When a typical UE has the task ${\cal T}_i$, the arrival rate at the \blue{$s_i$ tier} SAT, the \blue{$h_i$ tier} HAP, and the \blue{$u_i$ tier} UAV is $\Lambda_{s,i}=\frac{{\cal A}_{s}\lambda_{ue,total}}{\lambda_{sat}}$, $\Lambda_{h,i}=\frac{{\cal A}_{h}\lambda_{ue,total}}{\lambda_{hap}}$ and $\Lambda_{u,i}=\frac{{\cal A}_{u}\lambda_{ue,total}}{\lambda_{uav}}$,  respectively, where $\lambda_{ue,total}=\lambda_{ue}\lambda_{uav}$.}

Due to the limited computational and communication capacity of SATs, HAPs, and UAVs, we assume that the computing buffer of each SAT, HAP, and UAV is bounded by ${\cal N}_s$, ${\cal N}_h$, and ${\cal N}_u$, respectively. \iotj{The arrived but not yet executed tasks will be queued in buffers.} And the SATs, HAPs, and UAVs do not provide service to additional UEs when their computing buffers are full. As stated in \cite{zhang2021computation}, the probabilities that the buffers of the \blue{$s_i$ tier} SAT, the \blue{$h_i$ tier} HAP, and the \blue{$u_i$ tier} UAV are not full are defined as 
\begin{align}\label{ofld sat}
P_{sat,i}^{ofld} =1-\frac{(1-\varrho_{s,i})\varrho_{s,i}^{{\cal N}_s}}{1-\varrho_{s,i}^{{\cal N}_s+1}},
\end{align}
\begin{align}\label{ofld hap}
P_{hap,i}^{ofld} =1-\frac{(1-\varrho_{h,i})\varrho_{h,i}^{{\cal N}_h}}{1-\varrho_{h,i}^{{\cal N}_h+1}},
\end{align}
\begin{align}\label{ofld uav}
P_{uav,i}^{ofld} =1-\frac{(1-\varrho_{u,i})\varrho_{u,i}^{{\cal N}_u}}{1-\varrho_{u,i}^{{\cal N}_u+1}},
\end{align}
where $\varrho_{s,i}=\frac{\Lambda_{s,i}}{\mu_{s,i}}$, $\varrho_{h,i}=\frac{\Lambda_{h,i}}{\mu_{h,i}}$ and $\varrho_{u,i}=\frac{\Lambda_{u,i}}{\mu_{u,i}}$.

\section{Coverage Probability and Association Probability}\label{coverage probability}
In this network, there are a total number of $\cal M$ tasks in the system, and the typical UE with task ${\cal T}_i$ can be served by the edge server with service $\mathcal{S}_i$, $1\le i\le \mathcal{M}$. \blue{Recall that} we denote the SATs with service $\mathcal{S}_i$ as the $s_i$ tier SATs, the number of $s_i$ tier SATs is $N_{sq,i}=q_iN_s$, and the number of offloadable $s_i$ tier SATs is $N_{s,i}=N_{sq,i}P_{sat,i}^{ofld}$. Similarly, the density of the $h_i$ tier HAPs is $\lambda_{hapq,i}=q_i\lambda_{hap}$, and the density of offloadable HAPs in the $h_i$ tier is $\lambda_{hap,i}=P_{hap,i}^{ofld}\lambda_{hapq,i}$. We use $\lambda_{uavq,i}=\chi_u\lambda_{uav}q_i$ and $\lambda_{uav,i}=P_{uav,i}^{ofld}\lambda_{uavq,i}$ to represent the density of the $u_i$ tier UAVs and that of offloadable $u_i$ tier UAVs existing in the network. $P_{sat,i}^{ofld}$, $P_{hap,i}^{ofld}$ and $P_{uav,i}^{ofld}$ are obtained from \eqref{ofld sat}, \eqref{ofld hap} and \eqref{ofld uav}. The density of all cluster UEs with task $\mathcal{T}_i$ is $\lambda_{ue,i}=\lambda_{ue}\lambda_{uav}q_i$. The system is a multi-tier network that includes multiple tasks and service types. \iotjmr{To maintain model tractability and obtain tractable performance results, edge nodes with different service types are assigned orthogonal resource blocks, while different space and air edge tiers generally operate in different frequency bands or employ interference-management mechanisms, so the interference among edge nodes with different service types and cross-tier interference can be reasonably approximated as negligible \cite{zhang2021computation, wu2025sagin}. UEs within the same cluster adopt a resource allocation strategy based on Orthogonal Frequency Division Multiple Access (OFDMA), consequently, there is theoretically no mutual interference among \red{UEs within the same cluster} \cite{qin2023downlink}.}



\subsection{Downlink Coverage Probability}
\riotj{The coverage probability characterizes the wireless access reliability of each edge tier. To derive the downlink coverage probability, we first characterize the distance distributions between the edge nodes and the typical UE.}
\subsubsection{Distance Distribution}
\blue{In the following lemmas, we provide the relevant distance distributions.}
\begin{lemma}
For the UAV2UE downlink, the CDF and probability density function (PDF) of the distance from the typical UE to its serving UAV are as follows \cite{qin2023downlink}
\begin{align}
{F_{{R_{u2ue}}}}(x)\! =\! 
\begin{cases}
\!0, &  x\le {a_{u}}\\
\!\frac{{ ({x^2} - {a_{u}^2})}}{{ {{\cal R}^2}}}, & {a_{u}} < x \le \sqrt {{{\cal R}^2} + a_{u}^2}\\
\!1,  & \sqrt {{{\cal R}^2} + a_{u}^2}\le x
\end{cases} ,
\end{align}
and
\begin{equation}
{f_{{R_{u2ue}}}}(x) = 
\begin{cases}
\frac{{2x}}{{{{\cal R}^2}}},&{a_{u}} \le x \le \sqrt {{{\cal R}^2} + a_{u}^2}\\
0,& else
\end{cases},
\end{equation}

\end{lemma}


\begin{lemma}
For the HAP2UE downlink, the CDF and PDF of the distance between the typical UE and the nearest HAP are given by
\begin{align}
{F_{R_{h2ue}}}\!({x})\!=\!
\begin{cases}
\!0, &x \!< \!a_{h}  \\
\!1\!-\!\exp(\!-\lambda_{hap}\pi(x^2\!-\!a_{h}^2)),  &a_{h}\!\le \!x  \\   
\end{cases},
\label{CDF H-U}
\end{align}
and
\begin{align}
\label{PDF HAP-Ueq}
{f_{R_{h2ue}}}\!( x)\! =\!
\begin{cases}
\! 2{\lambda _{ hap}}\pi x {\exp {( {\!  - \! {\lambda _{ hap}}\pi(x^2\! -\! a_{h}^2)} )}},  &\! \! a_{h}\le x\\
\! 0, &\! \!  else
\end{cases}\! \!.
\end{align}
\end{lemma}
\emph{Proof}: For the specific proof, please refer to \cite{andrews2016primer}.

\begin{lemma}
For the SAT2UE downlink, the CDF and PDF of the distance from the typical UE to its nearest SAT are as follows \cite{talgat2020nearest}
\begin{align}
&{F_{R_{s2ue}}}({x})=\nonumber\\
&\begin{cases}
\!0,& \!\!\!\!{x} < {a_s}\\
\!\!1 \!\!-\! \!{[ {1 \!\!-\! \frac{1}{\pi } \!\arccos {( \!{1\! - \! \frac{x^2 - a_s^2}{{2{r_e}{r_s}}}} )}} ]^{{N_{s}}}},&\!\! \!\!{a_s} \!\le\! {x}\! < \!d_{max}(\theta_c) \\
\!\!1 \!\!-\!\![1\!\!-\!\frac{1}{\pi }\arccos ({\frac{r_e}{r_e+a_s} }) ]^{{N_{s}}},& \!\!\!\!d_{max}(\theta_c) \le {x}
\end{cases},
\label{CDF S-U}
\end{align}
and the PDF of distance ${R_{s2ue}}$ is 
\begin{align}
&\!\!f_{R_{s2ue}}(x)= \nonumber \\
&\!\!\begin{cases}
\frac{x{N_{s}}}{{\pi {r_e}{r_s}}{\sqrt {1 \!-\! {( {1 \!- \! \frac{x^2 - a_s^2}{2{r_e}{r_s}}})^2}} }}{[ {1\! -\! {\frac{1}{\pi }}\arccos\!{( {1\! \!-\!\!\frac{x^2 - a_s^2}{2{r_e}{r_s}}} )}} ]^{{N_{s}} - 1}},\\& \!\!\!\!\!\!\!\!\!\!\!\!\!\!\!\!\!\!\!\!\!\!\!\!\!\!\!\!\!\!\!\!\!\!\!\!\!\!\!\!\!\!\!\!\!\!\!\!{{a_s}\! < {x} <\! d_{max}(\theta_c)}\\
0,& \!\!\!\!\!\!\!\!\!\!\!\!\!\!\!\!\!\!\!\!\!\!\!\!\!\!\!\!\!\!\!\!\!\!\!\!\!\!\!\!\!\!\!\!\!\!\!\!\!\!\!\!\!\!\!else
\end{cases},
\label{S-U pdf}
\end{align}

\noindent where $d_{max}(\theta_c)=\sqrt{r_e^2+r_s^2-2r_er_s\cos\theta_c}$, $\theta_c = 
\begin{cases}
             \arcsin(\frac{r_s}{r_e}\sin \theta_s)-\theta_s, & \theta_s < \arcsin(\frac{r_e}{r_s})\nonumber\\
             \arccos(\frac{r_e}{r_s}), & \theta_s \geq \arcsin(\frac{r_e}{r_s})
\end{cases}$.
\end{lemma}

\subsubsection{Downlink Coverage Probability of UAV}
Due to the short distance between UAVs and UEs, the interference between them cannot be ignored. For the UAV2UE downlink, the SINR at the typical UE with task $\mathcal{T}_i$ from \blue{the serving \blue{$u_i$ tier} offloadable cluster UAV} located at $x_0$ is given by
\begin{align}
\begin{cases}
\mathrm{SINR}_{u,l}^D\!=\!\frac{{p_{u}}\eta_l(\frac{c}{4\pi f_{u}})^{\alpha _{l}}R_{l2ue}^{ - {\alpha _{l}}}{G_{l}}}{\sigma_m^2+{\cal I}_{\rm agg}^ {\rm UAV2UE}}, & \!\!\!\text{in the case of LoS}\\
\mathrm{SINR}_{u,n}^D\!=\!\frac{{p_{u}}\eta_n(\frac{c}{4\pi f_{u}})^{\alpha_{n}}R_{n2ue}^{ - {\alpha_{n}}}{G_{n}}}{\sigma_m^2+{\cal I}_{\rm agg}^ {\rm UAV2UE}}\!, & \!\!\!\text{in the case of NLoS}\nonumber
\end{cases},
\end{align}
where $\sigma_m^2$ is the noise power at the UE \blue{and} ${\cal I}_{\rm agg}^ {\rm UAV2UE}$ is the aggregate interference power in the UAV downlink. Referring to \cite{alzenad2019coverage}, we assume all UAVs with service $\mathcal{S}_i$ except the serving UAV act as interference. Thus, ${\cal I}_{{\rm agg}}^ {{\rm UAV2UE}}$ is defined as 
\begin{align}
&{\cal I}_{{\rm agg}}^ {{\rm UAV2UE}} =\!\sum\limits_{x_j\in \Phi_{{\rm LUAV}, i}/x_0}\!\!\!\!{p_{u}}\eta_l(\frac{c}{4\pi f_{u}})^{\alpha _{l}}D_{l2ue,x_j}^{ - {\alpha _{l}}}{G_{l,x_j}} \nonumber\\
&\qquad \!+\! \sum\limits_{x_j\in \Phi_{{\rm NUAV},i}/x_0}\!\!\!\!{p_{u}}\eta_n(\frac{c}{4\pi f_{u}})^{\alpha_{n}}D_{n2ue,x_j}^{ - {\alpha_{n}}}{G_{n,x_j}},
\label{Iuav2mu}
\end{align}
where $D_{l2ue,x_j}$ and $D_{n2ue,x_j}$ mean the Euclidean distances between the interfering UAVs and the typical UE in LoS and NLoS conditions, respectively. $\Phi_{\mathrm{NUAV},i}$ and $\Phi_{\mathrm{LUAV},i}$ are the \red{NLoS and LoS UAV sets} with service $\mathcal{S}_i$, respectively. For different UEs, the subsets $\Phi_{\mathrm{LUAV},i}$ and $\Phi_{\mathrm{NUAV},i}$ are different, but $\Phi_{\mathrm{UAV},i}=\Phi_{\mathrm{LUAV},i} \cup  \Phi_{\mathrm{NUAV},i}$ remain the same. $G_{l,x_j}$ and $G_{n,x_j}$ \blue{\red{follow} a distribution as given in} \eqref{UAV fading gamma}, \blue{and they} represent the fading gains.

There are two cases for the typical UE connecting with the cluster UAV: (i) the UE connects with the cluster UAV under the LoS condition; (ii) UE connects with the cluster UAV under the NLoS condition. Next, we derive the UAV downlink coverage probability and the Laplace transform of interference in the following lemma.
\begin{lemma}\label{lemma UAV downlink cp}
The downlink coverage probability \blue{when associating with} \blue{$u_i$ tier} offloadable UAV, $P_{{uav,i}}^D$ is
\begin{align}\label{down cp uav}
P_{{uav},i}^D\!&=\int_{a_u}^{\sqrt{a_{u}^2+{\cal R}^2}} \Big[\blue{{P^{\rm UAV}_l}(\sqrt{x^2-a_{u}^2})}P_{luav,i}^{D}(x)\nonumber\\
&\qquad+ \blue{P^{\rm UAV}_n(\sqrt{x^2-a_{u}^2})}P_{nluav,i}^{D}(x)\Big]{\frac{{2x}}{{{\cal R}^2}}}\mathrm{d}x\nonumber\\
&= \sum\limits_{k_l=1}^{m_l} { \binom{m_l}{k_l} }(-1)^{k_l+1}\!\!\int_{a_u}^{\sqrt{a_{u}^2+{\cal R}^2}}\!\!{P^{\rm UAV}_l}(\sqrt{x^2-a_{u}^2})\nonumber\\
&\qquad\times{\exp({-{s_l(x)}}{\sigma_m^2})}\mathcal{L}_{{\cal I}_{\rm agg}^ {\rm UAV2UE}}\Big({{s_l(x)}}\Big){\frac{{2x}}{{{\cal R}^2}}}\mathrm{d}x\nonumber\\
&\quad\!\!+\!\!\sum\limits_{k_n=1}^{m_n} { \binom{m_n}{k_n} }(-1)^{k_n+1}\!\!\int_{a_{u}}^{\sqrt{{a_{u}^2}+{\cal R}^2}}\!\!P^{\rm UAV}_n(\sqrt{x^2-a_{u}^2})\nonumber\\
&\qquad\!\!\times\!{\exp({-{s_n(x)}}{\sigma_m^2})}\mathcal{L}_{{\cal I}_{\rm agg}^ {\rm UAV2UE}}\Big({{s_n(x)}}\Big){\frac{{2x}}{{{\cal R}^2}}}\mathrm{d}x,
\end{align}
in which
\begin{align}\label{UAV downlink laplace}
& \mathcal{L}_{{\cal I}_{\rm agg}^ {\rm UAV2UE}}\Big({{s_{\upsilon}(x)}}\Big)\! =\!\exp\Big(\!\!\!-\!\!2\pi \lambda_{uav}\!\!\!\int_{a_{u}}^{\infty}  r{P^{\rm UAV}_l}(\sqrt{r^2-{a_{u}^2}})\nonumber\\
&\quad\times\!\big[1\!-\!(\frac{m_l}{m_l\!+\!{s_v(x)}\Xi_lr^{-\alpha _{l}}})^{m_l}\big]\mathrm{d}r\Big)\nonumber\\
&\!\times\!\exp\Big(\!\!\!-\!\!2\pi\lambda_{uav}\!\!\!\int_{a_{u}}^{\infty}\!\!\!\big[1\!\!-\!(\!\frac{m_n}{m_n+{s_{\upsilon}(x)}\Xi_nr^{-\alpha_{n}}})^{m_n}\!\big]\nonumber\\ 
&\quad\times rP^{\rm UAV}_n(\sqrt{r^2-a_{u}^2})\mathrm{d}r\Big), \quad \upsilon\in \{l,n\},
\end{align}
where $s_\upsilon(x) = k_{\upsilon}\mu_{\upsilon}(x)$, $\mu_{\upsilon}(x) = \frac{\beta_{\upsilon}m_{\upsilon}\tau x^{\alpha _{{\upsilon}}}}{{p_{u}}\eta_{\upsilon}(\frac{c}{4\pi f_{u}})^{\alpha _{{\upsilon}}}}$, $\beta_{\upsilon}=({m_{\upsilon}!})^{-1/m_{\upsilon}}$, ${\upsilon}\in{\{l,n\}}$, $\Xi_l={p_{u}}\eta_l(\!\frac{c}{4\pi f_{u}}\!)^{\alpha _{l}}$, $\Xi_n=\riotj{p_{u}}\eta_n(\!\frac{c}{4\pi f_{u}}\!)^{\alpha_{n}}$, ${P^{\rm UAV}_l}(\cdot)$ and $P^{\rm UAV}_n(\cdot )$ see \eqref{PL} and \eqref{PN}.
\end{lemma}
\begin{IEEEproof}
See Appendix \ref{proof lemma downlink CP UAV}.
\end{IEEEproof} 

\vspace{2pt}
\subsubsection{Downlink Coverage Probability of HAP}
\iotjmr{To make the following analysis tractable and concise, we assume that the interference from HAPs is negligible, owing to their relatively large distance from UEs and the use of interference mitigation techniques \cite{zhang2022outage}.} For the HAP2UE downlink, the SNR at the typical UE with task $\mathcal{T}_i$ from the connected serving \blue{$h_i$ tier} offloadable HAP is given by
\begin{align}
\mathrm{SNR}_h^D&=\frac{\rho^{h2ue}}{{\sigma_m^2}}=\frac{{p_{h}} (\frac{c}{4\pi f_{h}})^{\alpha_{h}}R_{h2ue}^{ - {\alpha_{h}}}{{|G_{h}|^2}}}{\sigma_m^2}.
\end{align}

The coverage probability of the HAP is given in the following lemma.
\begin{lemma}
\label{lemma CP HAP}
The downlink coverage probability \blue{when associating with} \blue{$h_i$ tier} offloadable HAP, $P_{{hap,i}}^{D}$ is
\begin{align}
\label{down cp hap equation}
&P_{{hap,i}}^{D}=2\pi\lambda_{hap,i} \int_{a_{h}}^{\infty} r\exp(-\lambda_{hap,i}\pi(r^2-a_{h}^2))\nonumber\\
&\times\!\!\Big[\sum\limits_{j=1}^{\alpha_{s,h}} \binom{\alpha_{s,h}}{j} (\!-\!1)^{j+1}\exp (-\frac{j\mu_{s,h}s_{hap}r^{\alpha_{h}}}{\beta_{s,hap}}) \Big]\mathrm{d}r,
\end{align}
where $s_{hap}=\frac{\tau\sigma_m^2}{p_{h}(\frac{c}{4\pi f_{h}})^{\alpha_{h}}}$, ${\alpha _{s,h}} = \frac{{m_{h}{{\left( {2{b_{h}} + \Omega_{h} } \right)}^2}}}{{4m_{h}b_{h}^2 + 4m_{h}{b_{h}}\Omega_{h}  + {\Omega_{h} ^2}}}$, ${\beta _{s,h}} = \frac{{4m_{h}b_{h}^2 + 4m_h{b_{h}}\Omega_{h}  + {\Omega_{h} ^2}}}{{m_{h}\left( {2{b_{h}} + \Omega_{h} } \right)}}$, $\mu_{s,h}=(\alpha_{s,h}!)^{(-\frac{1}{\alpha_{s,h}})}$.
\end{lemma}

 \begin{IEEEproof}
See Appendix~\ref{proof HAP downlink CP}.
 \end{IEEEproof}

\subsubsection{Downlink Coverage Probability of SAT}
\iotjmr{We assume that beamforming and interference suppression techniques \cite{kang2024terrestrial} can effectively mitigate interference from the SAT tier, and thus the interference from LEO SATs is neglected.} For the SAT2UE downlink, the SNR at the typical UE with task $\mathcal{T}_i$ from the connected serving \blue{$s_i$ tier} offloadable SAT is given by
\begin{equation}
\mathrm{SNR}_s^D=\frac{\rho^{s2ue} }{{\sigma_m^2}}=\frac{p_{s}{L_{d}(R_{s2ue})}{|{{G_{s}}} |^2}}{\sigma_m^2},
\end{equation}
where $\sigma_m^2$ is the noise power at the UE.

The coverage probability of the SAT is given in the following lemma. 
\begin{lemma}\label{lemma downlink CP SAT}
The downlink coverage probability \blue{when associating with} \blue{$s_i$ tier} offloadable SAT, $P_{{sat},i}^{D}$ is
\begin{align}\label{downcp sat}
&P_{{sat},i}^{D}=\nonumber\\
&\!\int_{a_s}^{d_{\rm max}(\theta_c)}\!\Big[\!\sum\limits_{j=1}^{\alpha_{s,s}}\!\! \binom{\alpha_{s,s}}{j}\!(-\!1)^{j+\!1}\!\exp(-\frac{j\mu_{s,s}s_{sat}x^2}{\beta_{s,s}})\Big]\nonumber\\ 
&\!\times\!\!\! \frac{x{N_{s,i}}}{{\pi {r_e}{r_s}}{\sqrt {1 \!-\! {(\! {1 \!- \! \frac{x^2 - a_s^2}{2{r_e}{r_s}}})^2}} }}\!{[{1\! \!-\!{\frac{1}{\pi }}\arccos{(\! {1\!\! -\!\!\frac{x^2\! -\! a_s^2}{2{r_e}{r_s}}}\! )}} ]\!^{{N_{s,i}}\! - \!1}}\mathrm{d}x,
\end{align}
where $s_{sat}=\frac{\tau\sigma_m^2}{p_{s}(\frac{c}{4\pi f_{s}})^{2}}$, $d_{max}(\theta_c)=\sqrt{r_e^2+r_s^2-2r_er_s\cos\theta_c}$, $\theta_c = 
\begin{cases}
             \arcsin(\frac{r_s}{r_e}\sin \theta_s)-\theta_s, & \theta_s < \arcsin(\frac{r_e}{r_s})\nonumber\\
             \arccos(\frac{r_e}{r_s}), & \theta_s \geq \arcsin(\frac{r_e}{r_s})
           \end{cases}$.
\end{lemma}
\begin{IEEEproof}
See Appendix \ref{proof lemma downlink CP SAT}.   
\end{IEEEproof}

\subsection{Association Probability}
According to the maximum biased average power-based association rule and \eqref{Ak expression}, we derive the association probabilities between the UE with task $\mathcal{T}_i$ and the $s_i$, $h_i$, and $u_i$ tiers, respectively.
\riotj{The association probabilities not only describe the access relationship between UEs and different edge tiers, but also determine the task arrival rates and computation loads of different edge tiers. Therefore, they serve as key intermediate quantities that connect wireless access reliability with computation delay analysis in a unified delay framework.}

\begin{lemma}\label{lemma AP}Association probability.
The UE with task $\mathcal{T}_i$ associates with $s_i$ tier, $h_i$ tier, and $u_i$ tier, the association probability ${\cal A}_k, k\in{\{s_i, h_i, u_i\}}$ is shown in \eqref{AP_sihiuavi tier},
\begin{figure*}
\begin{align}
&{{\cal A}_k}=\nonumber\\
&\begin{cases}
\chi_{u}\!\int_{{a_s}}^{{d_{max}(\theta_c)}} \Big(\mathbbm{1}({a_{h} \le { Q_{\rm S,H}}{x^{\frac{2}{{{\alpha_{h}}}}}} })\exp(\!-\!\lambda _{hapq,i}\pi(({ Q_{\rm S,H}}{x^{\frac{2}{{{\alpha_{h}}}}}})^2\!\!-\!a_{h}^2))\!+\!\!\mathbbm{1}( { Q_{\rm S,H}}{x^{\frac{2}{{{\alpha_{h}}}}}}\!\!<\!\! a_{h})\!\Big)\!\times \\
\quad\Big[\!(1\!\!-\!\!\frac{1}{{1 \!+\!{ e_1}\exp ( { \!-{ e_2}(\frac{{180}}{\pi }{{\tan }^{ \!-\! 1}}(\frac{a_{u}}{\sqrt{({ Q_{\rm S,NU}}{x^{\frac{2}{{{\alpha_{n}}}}}})^2\!-{a_{u}^2}}}) \!\!-\!{ e_1})} )}}) \!\Big((1\!\!-\!\!{\frac{{ ({{({Q_{\rm S, NU}}{x^{\frac{2}{{{\alpha_{n}}}}}})^2}}\! \!-\! a_{u}^2)}}{{ {{\cal R}^2}}}})\mathbbm{1}({a_{u}} \!<\! {Q_{\rm S, NU}}{x^{\frac{2}{\alpha_{n}}}}\! \le \!\!\sqrt {{{\cal R}^2}\! +\! a_{u}^2} )\! \\
\quad +\!\mathbbm{1}({Q_{\rm S, NU}}{x^{\frac{2}{\alpha_{n}}}}\!\! \le\!\! {a_{u}})\!\Big)\!+\! \frac{1}{{1 +{ e_1}\exp ( { \!-{ e_2}(\frac{{180}}{\pi }{{\tan }^{ \!\!-\! 1}}(\frac{a_{u}}{\sqrt{({ Q_{\rm S,LU}}{x^{\frac{2}{{{\alpha _{l}}}}}})^2\!-\!{a_{u}^2}}}) \!-\! { e_1})})}} \!\Big(\!(1\!\!-\!\!\frac{{({{({Q_{\rm S,LU}}{x^{\frac{2}{{{\alpha _{l}}}}}})^2}}\! \!-\! a_{u}^2)}}{{{{\cal R}^2}}})\mathbbm{1}({a_{u}} \!<\!{Q_{\rm S,LU}}{x^{\frac{2}{\alpha _{l}}}}\! \!\le\! \!\sqrt {{{\cal R}^2} \!+\! a_{u}^2} )\! \\
\quad+\!\mathbbm{1}({Q_{\rm S,LU}}{x^{\frac{2}{\alpha _{l}}}} \!\le\! {a_{u}} )\!\Big)\!\Big]\!\frac{{x{N_{sq,i}}}}{{\pi {r_e}{r_s}\sqrt {1\!-\! {{(1\!-\! \frac{{{x^2} \!- a_s^2}}{{2{r_e}{r_s}}})}^2}} }}{[1\!\!-\!\!\frac{1}{\pi }\arccos (1\!-\! \frac{{{x^2} \!\!-a_s^2}}{{2{r_e}{r_s}}})]^{{N_{sq,i}}\!-\!1}}{\rm d}x+(1\!\!-\!\!\chi_{u})\!\int_{{a_s}}^{{d_{max}(\theta_c)}} \Big(\mathbbm{1}({a_{h} \le { Q_{\rm S,H}}{x^{\frac{2}{{{\alpha_{h}}}}}} }) \\
\quad\exp(\!-\!\lambda _{hapq,i}\pi(\!({ Q_{\rm S,H}}{x^{\frac{2}{{{\alpha_{h}}}}}})^2\!\!-\!a_{h}^2)\!)\!\!+\!\mathbbm{1}( { Q_{\rm S,H}}{x^{\frac{2}{{{\alpha_{h}}}}}}\!\le \!a_{h})\!\Big)\frac{{x{N_{sq,i}}}}{{\pi {r_e}{r_s}\sqrt {1\! -\! {{(1\! -\! \frac{{{x^2} \!-a_s^2}}{{2{r_e}{r_s}}})}^2}} }}{\![1\! \!-\! \frac{1}{\pi }\arccos (1\!\!-\! \frac{{{x^2}\! \!-a_s^2}}{{2{r_e}{r_s}}})]^{{N_{sq,i}}\!-\!1}}{\rm d}x, &\!\!\!\!\!\!\! \!\!\!\!\!\!\!\!\!\!\!\!\!\!\!\!\!\!\!\! k={s_i}\\
\!\chi_{u}\!\!\int_{a_{h}}^\infty\!\Big[\!(1\!\!-\!\frac{1}{{1\! +{ e_1}\!\exp ( \!{ - { e_2}(\frac{{180}}{\pi }{{\tan }^{\! - \!1}}(\frac{a_{u}}{ \sqrt{{(Q_{\rm H,NU}x^{\frac{\alpha_{h}}{\alpha_{n}}})^2}\! -\! {a_{u}^2}}}) \!-\! { e_1})})}})\Big(\!(\!1\!\!-\!\frac{{ ({(Q_{\rm H,NU}x^{\frac{\alpha_{h}}{\alpha_{n}}})^2}\!\! -\! {a_{u}^2})}}{{ {{\cal R}^2}}}){\mathbbm{1}(a_{u}\!<\! Q_{\rm H,NU}x^{\frac{\alpha_{h}}{\alpha_{n}}} \!\le\! \sqrt {{{\cal R}^2}\! +\! a_{u}^2})}   \\
\quad+\!\mathbbm{1}(Q_{\rm H,NU}x^{\frac{\alpha_{h}}{\alpha_{n}}}\!\!\le\! a_{u}\!)\!\Big)\!\!+\!\!\frac{1}{{1 +{ e_1}\!\exp (\! { - { e_2}(\frac{{180}}{\pi }{{\tan }^{ \!- \!1}}(\!\frac{a_{u}}{\sqrt{{(Q_{\rm H,LU}x^{\frac{\alpha_{h}}{\alpha_{l}}})^2} - {a_{u}^2}}}) - { e_1})} )}} \!\Big(\!(1\!\!-\!\frac{{({(Q_{\rm H,LU}x^{\frac{\alpha_{h}}{\alpha_{l}}})^2}\! - \!{a_{u}^2})}}{{{{\cal R}^2}}}) \\
\quad\times\! {\mathbbm{1}(a_{u}\!<\! Q_{\rm H,LU}x^{\frac{\alpha_{h}}{\alpha_{l}}}\! \le\! \sqrt {{{\cal R}^2} \!+\! a_{u}^2})} \!+\!\!\mathbbm{1}(Q_{\rm H,LU}x^{\frac{\alpha_{h}}{\alpha_{l}}}\!\le\! a_{u})\Big)\Big]\!\!\Big[\mathbbm{1}({Q_{\rm H,S}}x^{\frac{\alpha _{h}}{2}}\!\le\!{a_s})\!+\!\!\mathbbm{1}({a_s}\!<\!{Q_{\rm H,S}}x^{\frac{\alpha _{h}}{2}}\!\le\! {d_{max}(\theta_c)}) \\
\quad\times\! {(1\! - \!\frac{1}{\pi}\!\arccos {( {1\! - \! \frac{(Q_{{\rm{H}},{\rm{S}}}x^{\frac{\alpha _{h}}{2}})^2 \! - \! a_{s}^2}{{2{r_e}({r_e\!+\!a_{s}})}}} )} )^{ {N_{sq,i}}}}\!\!+\!\!\mathbbm{1}(d_{max}(\theta_c) \!<\! {{Q_{\rm H,S}}x^{\frac{\alpha _{h}}{2}}})(1\!\!-\!\!\frac{1}{\pi }\arccos( {\frac{r_e}{r_e+a_s} } ))^{ {N_{sq,i}}}\Big] \\
\quad\times 2{\lambda_{hapq,i}}\pi x {\exp {( \!{ -\! {\lambda_{hapq,i}}\pi(x^2\!-\!a_{h}^2)} )}} {\rm d}x \\
\quad+(1\!-\!\chi_{u})\!\!\int_{a_{h}}^\infty\!\Big[\mathbbm{1}({Q_{\rm H,S}}x^{\frac{\alpha _{h}}{2}}\!\le\!{a_s})\!+\!\!\mathbbm{1}({a_s}\!<\!{Q_{\rm H,S}}x^{\frac{\alpha _{h}}{2}}\!\le\!{d_{max}(\theta_c)}){(1\! - \!\frac{1}{\pi}\arccos {( {1\! - \! \frac{(Q_{{\rm{H}},{\rm{S}}}x^{\frac{\alpha _{h}}{2}})^2 \! -  a_{s}^2}{{2{r_e}({r_e+a_{s}})}}} )} )^{ {N_{sq,i}}}} \\
\quad+\!\mathbbm{1}(d_{max}(\theta_c) \!<\! {{Q_{\rm H,S}}x^{\frac{\alpha _{h}}{2}}})(1-\frac{1}{\pi }\arccos( {\frac{r_e}{r_e+a_s} } ))^{ {N_{sq,i}}}\Big]2{\lambda_{hapq,i}}\pi x {\exp {( { - {\lambda_{hapq,i}}\pi(x^2-a_{h}^2)} )}} {\rm d}x,&\!\!\! \!\!\!\!\!\!\!\!\!\!\!\!\!\!\!\! \!\!\!\!\!\!\!\!\!\!\!  k={h_i}\\
\!\chi_{u}\!\!\int_{a_{u}}^{\sqrt{{\cal R}^2+a_{u}^2}}\!\frac{1}{{1 +{ e_1}\!\exp \left( \!{ - { e_2}(\frac{{180}}{\pi }{{\tan }^{ - 1}}(\frac{a_{u}}{\sqrt{x^2-a_{u}^2}}) - { e_1})} \right)}}[\mathbbm{1}({a_{h}\!\!<\!\!({Q_{\rm LU,H}}x^{\frac{\alpha _{l}}{\alpha _{h}}}})) {\exp {( { \!- {\lambda _{ hapq,i}}\pi(({Q_{\rm LU,H}}x^{\frac{\alpha _{l}}{\alpha _{h}}})^2\!-\!a_{h}^2)} )}}\!  \\
\quad+\!\mathbbm{1}({Q_{\rm LU,H}}x^{\frac{\alpha _{l}}{\alpha _{h}}}\!\le\! a_{h})]\!\Big[\mathbbm{1}(Q_{\rm LU,S}x^{\frac{\alpha_{l}}{2}}\!\le\! a_s)\!+\!\mathbbm{1}(a_s\!<\! Q_{\rm LU,S}x^{\frac{\alpha_{l}}{2}}\le d_{max}(\theta_c)){(1\! \!-\! \!\frac{1}{\pi}\arccos {( {1\! \!-\! \! \frac{(Q_{{\rm{LU}},{\rm{S}}}x^{\frac{\alpha _{l}}{2}})^2 \! - a_{s}^2}{{2{r_e}({r_e+a_{s}})}}} )} )^{ {N_{sq,i}}}} \\
\quad\!+\!\mathbbm{1}(d_{max}(\theta_c)\!<\! Q_{\rm LU,S}x^{\frac{\alpha_{l}}{2}})(1\!-\!\frac{1}{\pi }\arccos( {\frac{r_e}{r_e+a_s} } ))^{ {N_{sq,i}}}\Big] \frac{{2x}}{{{\cal R}^2}}{\rm d}x \\
+\chi_{u}\!\!\int_{a_{u}}^{\sqrt {{{\cal R}^2} + a_{u}^2}} (1\!-\!\frac{1}{{1 +{ e_1}\exp ( {\! - { e_2}(\frac{{180}}{\pi }{{\tan }^{ - 1}}(\frac{a_{u}}{\sqrt{x^2-a_{u}^2}}) - { e_1})} )}})\Big[\mathbbm{1}({a_{h}\!<\!Q_{\rm NU,H}x^{\frac{\alpha_{n}}{\alpha_{h}}}})\exp(-\lambda_{hapq,i}\pi((Q_{\rm NU,H}x^{\frac{\alpha_{n}}{\alpha_{h}}})^2-a_{h}^2)) \\
\quad+\!\mathbbm{1}(Q_{\rm NU,H}x^{\frac{\alpha_{n}}{\alpha_{h}}} \!\le \!a_{h})\Big]\!\Big[\mathbbm{1}(Q_{\rm NU,S}x^{\frac{\alpha_{n}}{2}} \!\le\! {a_s})\!+\!\mathbbm{1}({a_s}<{Q_{\rm NU,S}x^{\frac{\alpha_{n}}{2}}}\! \le \!{d_{max}(\theta_c)} ){(1\! - \!\frac{1}{\pi}\arccos {( {1\! - \! \frac{(Q_{{\rm{NU}},{\rm{S}}}{x^{\frac{\alpha_{n}}{2}}})^2 \! - a_{s}^2}{{2{r_e}({r_e+a_{s}})}}} )} )^{{N_{sq,i}}}}  \\
\quad + \!\mathbbm{1}({{d_{max}(\theta_c)} \le {Q_{\rm NU,S}x^{\frac{\alpha_{n}}{2}}}}) (1-\frac{1}{\pi }\arccos( {\frac{r_e}{r_e+a_s} } ))^{{N_{sq,i}}} \Big]  \frac{{2x}}{{{{\cal R}^2}}}{\rm d}x,& \!\!\! \!\!\!\!\!\!\!\!\!\!\! \!\!\! \!\!\!\!\!\!\!\!\!\!\!\!\!\!\!k={u_i}
\end{cases},
\label{AP_sihiuavi tier}
\end{align}   
\hrulefill
\end{figure*}
where
\begin{align}
\begin{cases}
&\!\!\!\!\!\!Q_{\rm LU, H}\!=\! (\frac{p_{h}B_{h}}{\eta_lp_{u}B_{u}})^{\frac{1}{\alpha_{h}}}(\frac{4\pi f_{u}}{c})^{\frac{\alpha_{l}}{\alpha_{h}}}(\frac{c}{4\pi f_{h}})\\
&\!\!\!\!\!\!Q_{\rm LU, S}\!=\! (\frac{p_{s}B_{s}}{\eta_lp_{u}B_{u}})^{\frac{1}{2}}(\frac{4\pi f_{u}}{c})^{\frac{\alpha_{l}}{2}}(\frac{c}{4\pi f_{s}})
 \end{cases},\label{Q_LU}
\end{align}

\begin{align}
 \begin{cases}\label{Q_NU}
&\!\!\!\!\!\!Q_{\rm NU, H}\!=\!(\frac{p_{h}B_{h}}{\eta_np_{u}B_{u}})^{\frac{1}{\alpha_{h}}}(\frac{4\pi f_{u}}{c})^{\frac{\alpha_{n}}{\alpha_{h}}}(\frac{c}{4\pi f_{h}})\\
&\!\!\!\!\!\! Q_{\rm NU, S}\!=\! (\frac{p_{s}B_{s}}{\eta_np_{u}B_{u}})^{\frac{1}{2}}(\frac{4\pi f_{u}}{c})^{\frac{\alpha_{n}}{2}}(\frac{c}{4\pi f_{s}})
\end{cases},
\end{align}

\begin{align}
\begin{cases}\label{Q_S}
&\!\!\!\!\!\!Q_{\rm S,LU}\!=\!(\frac{\eta_lp_{u}B_{u}}{p_{s}B_{s}})^{\frac{1}{\alpha_{l}}}(\frac{4\pi f_{s}}{c})^{\frac{2}{\alpha_{l}}}(\frac{c}{4\pi f_{u}})\\
&\!\!\!\!\!\!Q_{\rm S,H}\!=\!(\!\frac{p_{h}B_{h}}{p_{s}B_{s}}\!)^{\frac{1}{\alpha_{h}}}(\frac{4\pi f_{s}}{c})^{\frac{2}{\alpha_{h}}}(\frac{c}{4\pi f_{h}})\\
&\!\!\!\!\!\!Q_{\rm S,NU}\!=\!(\!\frac{\eta_np_{u}B_{u}}{p_{s}B_{s}}\!)^{\frac{1}{\alpha_{n}}}(\frac{4\pi f_{s}}{c})^{\frac{2}{\alpha_{h}}}(\!\frac{c}{4\pi f_{u}}\!)\\
\end{cases},
\end{align}

\begin{align}
\begin{cases}\label{Q_H}
&\!\!\!\!\!\!Q_{\rm H,NU}\!=\!(\!\frac{\eta_np_{u}B_{u}}{p_{h}B_{h}}\!)^{\frac{1}{\alpha_{n}}}\!(\frac{4\pi f_{h}}{c})\!^{\frac{\alpha_{h}}{\alpha_{n}}}\!(\!\frac{c}{4\pi f_{u}}\!)\\
&\!\!\!\!\!\!Q_{\rm H,LU}\!=\!(\!\frac{\eta_lp_{u}B_{u}}{p_{h}B_{h}}\!)^{\frac{1}{\alpha_{l}}}\!(\!\frac{4\pi f_{h}}{c}\!)^{\frac{\alpha_{h}}{\alpha_{l}}}(\!\frac{c}{4\pi f_{u}}\!)\\
&\!\!\!\!\!\!Q_{\rm H,S}\!=\!(\!\frac{p_{s}B_{s}}{p_{h}B_{h}}\!)^{\frac{1}{2}}(\!\frac{4\pi f_{h}}{c}\!)\!^{\frac{\alpha_{h}}{2}}\!(\!\frac{c}{4\pi f_{s}}\!)\\
\end{cases}.
\end{align}
\end{lemma}
\begin{IEEEproof}
See Appendix~\ref{proof lemma AP}.
\end{IEEEproof}

\subsection{Uplink Coverage Probability}
\subsubsection{Distance Distribution}
In order to calculate the uplink coverage probability, we need to \blue{derive} the nearest distance distribution of different links.

Recall that the serving UAV is assumed to serve the UEs in its cluster, the distance between the cluster UAV and the typical UE is $R_{ue2u}$. The PDF of $R_{ue2u}$ denoted by $f_{R_{ue2u}} (x)$ is  
\begin{equation}
{f_{{R_{ue2u}}}}(x) = 
\begin{cases}
\frac{{2x}}{{{{\cal R}^2}}},&{a_{u}} < x \le \sqrt {{{\cal R}^2} + a_{u}^2}\\
0,& else
\end{cases},
\end{equation}
where $\cal R$ is the radius of the UE cluster.

\begin{lemma}
For the UE2SAT uplink, the PDF of distance 
$R_{ue2s}$ between the typical UE and the serving SAT is\cite{talgatanalysis2024}
\begin{align}
&{f_{{R_{ue2s}}}}(x) = \nonumber\\
&\begin{cases}
                                \frac{1}{\theta_c r_e r_s}\frac{x}{\sqrt{1-{(\frac{r_e^2+r_s^2-x^2}{2r_er_s})^2}}}, & a_s<x\le d_{max}(\theta_c)\\
                                0, & \text{else}
                              \end{cases},
\end{align}
where $d_{max}(\theta_c)=\sqrt{r_e^2+r_s^2-2r_er_s\cos\theta_c}$, $\theta_c = \begin{cases}
             \arcsin(\frac{r_s}{r_e}\sin \theta_s)-\theta_s, & \theta_s < \arcsin(\frac{r_e}{r_s})\nonumber\\
             \arccos(\frac{r_e}{r_s}), & \theta_s \geq \arcsin(\frac{r_e}{r_s})
           \end{cases}$.
\end{lemma}

\begin{lemma}
For the UE2HAP uplink, the PDF of distance $R_{ue2h}$ between the typical UE and the serving HAP is given by
\begin{align}
{f_{{R_{ue2h}}}}(x)\!=\! 
\begin{cases}
\!2\pi\lambda_{hap}x\exp({-\lambda_{hap}\pi (x^2-a_{h}^2)}),&a_{h}\le x\\
\!0,& else
\end{cases}.
\end{align}
\end{lemma}
\begin{IEEEproof}
For the specific proof, please refer to \cite{andrews2016primer}.
\end{IEEEproof} 

\subsubsection{Uplink Coverage Probability of \blue{UAV}}
For the UE2UAV uplink, the SINR at the \blue{$u_i$ tier} offloadable cluster UAV from the typical UE with task $\mathcal{T}_i$ located at $u_0$ is given by
\begin{align}
\begin{cases}
  \! \! \mathrm{SINR}_{u,l}^U\!=\!\!\frac{\eta_l\rho_l\!G_{l}\!(\!\frac{c}{4\pi f_{u}}\!)^{\alpha_{l}}R_{ue2u}^{\!-\!(1\!-\epsilon_l\!)\alpha_{l}}}{{{\cal I}^{\rm UE2UAV}_\fuhaoiotj{\rm agg}+\sigma_{uav}^2}},&\!\!\!\!\!\text{in the case of LoS}\\
 \! \! \mathrm{SINR}_{u,n}^U\!\!=\!\!\frac{\eta_n\rho_n\!G_{n}\!(\!\frac{c}{4\pi f_{u}}\!)^{\alpha_{n}} R_{ue2u}^{\!-\!(1\!-\epsilon_n\!)\alpha_{n}}}{{{\cal I}^{\rm UE2UAV}_\fuhaoiotj{\rm agg}+\sigma_{uav}^2}}, &\!\!\!\!\!\text{in the case of NLoS}\nonumber
\end{cases}\!\!,
\end{align}
where $\sigma_{uav}^2$ is the noise power of UAV \blue{and} ${\cal I}^{\rm UE2UAV}_\fuhaoiotj{\rm agg}$ is the aggregate interference for the uplink. 
When \blue{a} UAV provides service to its typical UE in the cluster, they may be interfered with by multiple typical UEs located in other clusters connected to their center UAVs. We assume that in the uplink, the interfering UEs are defined as the UEs with task $\mathcal{T}_i$ in each cluster except the typical UE located at $u_0$.
\begin{align}
&{\cal I}_{\rm agg}^ {\rm UE2UAV}\! =\! \sum\limits_{u_j\in \Phi_{\mathrm{M},i}^{ll}}\! \rho_l R_{ue2u,u_j}^{\epsilon_l\alpha_{l}}\eta_l G_{l}(\frac{c}{4\pi f_{u}D_{ue2u,u_j}})^{\alpha_{l}}\nonumber\\  
&\qquad\quad+\sum\limits_{u_j\in \Phi_{\mathrm{M},i}^{nl}}\! \rho_n R_{ue2u,u_j}^{\epsilon_n\alpha_{n}}\eta_l G_{l}(\frac{c}{4\pi f_{u}D_{ue2u,u_j}})^{\alpha_{l}}\nonumber\\  
&\qquad\quad+ \sum\limits_{u_j\in \Phi_{\mathrm{M},i}^{ln}}\! \rho_l R_{ue2u,u_j}^{\epsilon_l\alpha_{l}}\eta_n G_{n}(\frac{c}{4\pi f_{u}D_{ue2u,u_j}})^{\alpha_{n}}\nonumber\\    
&\qquad\quad+ \sum\limits_{u_j\in \Phi_{\mathrm{M},i}^{nn}}\! \rho_n R_{ue2u,u_j}^{\epsilon_n\alpha_{n}}\eta_n G_{n}(\frac{c}{4\pi f_{u}D_{ue2u,u_j}})^{\alpha_{n}},
\end{align}
where $\Phi_{\mathrm{M},i}^{ll}$, $\Phi_{\mathrm{M},i}^{nl}$, $\Phi_{\mathrm{M},i}^{ln}$, $\Phi_{\mathrm{M},i}^{nn}$ are subsets of $\Phi_{\mathrm{M},i}\backslash u_0$ that denote the locations of interfering UEs with $\mathcal{T}_i$ which establish LoS/NLoS links with their cluster UAVs and have LoS/NLoS links with the cluster UAVs, respectively, $R_{ue2u,u_j}$ denotes the \blue{distances} between the \blue{$u_i$ tier} offloadable UAVs and their serving UEs, and $D_{ue2u,u_j}$ represents the distances between the interfering UEs and the cluster UAV.

The uplink coverage probability \blue{when associating with a} UAV and the Laplace transform of interference ${\cal I}^{\rm UE2UAV}_\fuhaoiotj{\rm agg}$ are shown below \cite{qin2023uplink}
\begin{align}\label{UAV uplink CP}
&P_{uav,i}^{U}=\riotj{\int_{a_{u}}^{\sqrt{{a_{u}^2}+{\cal R}^2}}\Big[\blue{{P^{\rm UAV}_l}(\sqrt{x^2\!-\!a_{u}^2})}P_{luav,i}^{U}(x)}\!\nonumber\\
&\qquad\qquad\!\!+ \blue{P^{\rm UAV}_n(\sqrt{x^2\!-\!a_{u}^2})}P_{nluav,i}^{U}(x)\Big]\frac{2x}{{\cal R}^2}\mathrm{d}x\nonumber\\
&=\!\sum_{\varsigma\in\{l,n\}}\sum_{k_\varsigma=1}^{m_\varsigma}\binom{m_\varsigma}{k_\varsigma}\!(\!-1)^{k_\varsigma\!+\!1}\!\!\!\int_{a_{u}}^{\sqrt{{a_{u}^2}+{\cal R}^2}}\!P_\varsigma^{\rm UAV}(\sqrt{x^2\!-\!a_{u}^2})\nonumber\\
&\times\!\!\exp(\!-k_\varsigma\beta_\varsigma m_\varsigma s_\varsigma(x)\sigma_{\fuhaoiotj{uav}}^2){\cal L}_{{\cal I}^{\rm UE2UAV}_\fuhaoiotj{\rm agg}}(k_\varsigma\beta_\varsigma m_\varsigma s_\varsigma(x))\frac{2x}{{\cal R}^2} \mathrm{d}x,
\end{align}
in which
\begin{align}
&P_{luav,i}^{U}(x)\! \! \nonumber\\
&=\sum_{k_l=1}^{m_l}\!\!\binom{\!m_l\!}{\!k_l\!}\!(\!-\!1)^{k_l+1}\!\!\!\!\int_{a_{u}}^{\sqrt{{a_{u}^2}+{\cal R}^2}}\! \exp(\!-k_l\beta_l m_l s_l(x)\sigma_{uav}^2)\nonumber\\
&\quad\times\!{\cal L}_{{\cal I}^{\rm UE2UAV}_\fuhaoiotj{\rm agg}}(k_l\beta_l m_l s_l(x))\frac{2x}{{\cal R}^2}\mathrm{d}x,
\end{align}
\begin{align}
&P_{nluav,i}^{U}(x) \nonumber\\
&=\sum_{k_n=1}^{m_n}\!\!\binom{\!m_n\!}{\!k_n\!}\!(\!-1)^{k_n+1}\!\!\!\int_{a_{u}}^{\sqrt{{a_{u}^2}+{\cal R}^2}}\!\! \exp(\!-k_n\beta_n m_n s_n\!( x )\sigma_{uav}^2)\nonumber\\
&\quad\times\!{\cal L}_{{\cal I}^{\rm UE2UAV}_\fuhaoiotj{\rm agg}}(k_n\beta_n m_n s_n(x))\frac{2x}{{\cal R}^2}\mathrm{d}x,
\end{align}
where $s_l(x)=\frac{\tau x^{(1-\epsilon_l)\alpha_{l}}}{\rho_l\eta_l(\frac{c}{4\pi f_{u}})^{\alpha_{l}}}$, $s_n(x)=\frac{\tau x^{(1-\epsilon_n)\alpha_{n}}}{\rho_n\eta_n(\frac{c}{4\pi f_{u}})^{\alpha_{n}}}$, ${P^{\rm UAV}_l}(\cdot)$ and $P^{\rm UAV}_n(\cdot)$ \blue{are given in} \eqref{PL} and \eqref{PN}, and
\begin{align}
&{\cal L}_{{\cal I}^{\rm UE2UAV}_\fuhaoiotj{\rm agg}}(k_\upsilon\beta_\upsilon m_\upsilon s_\upsilon(x))\nonumber\\
& = \exp\blue{\Bigg(}\!-2\pi\lambda_{uav}\!\!\int_{a_{u}}^{\infty}\!\!\!\int_{a_{u}}^{\sqrt{a_{u}^2+{\cal R}^2}}\!\!\nonumber\\
&\quad\big[1\!\!-\!(\!\frac{m_l}{m_l\!+\!k_\upsilon\beta_\upsilon m_\upsilon s_\upsilon(x)\rho_l r^{\epsilon_l\alpha_{l}}\eta_l(\frac{c}{4\pi f_{u}d})^{\alpha_{l}}}\!)^{m_l}\big]\nonumber\\
&\quad\times P^{\rm UAV}_l(\!\sqrt{\!r^2\!-\!a_{u}^2})\!\frac{2r}{{\cal R}^2} d \!\cdot\! P^{\rm UAV}_l(\!\sqrt{d^2-a_{u}^2})\mathrm{d}r\mathrm{d}d\blue{\Bigg)}\nonumber\\
&\times\! \exp\blue{\Bigg(}\!-2\pi\lambda_{uav}\!\!\int_{a_{u}}^{\infty}\!\!\!\int_{a_{u}}^{\sqrt{a_{u}^2+{\cal R}^2}}\nonumber\\
&\quad\big[1\!\!-\!(\!\frac{m_l}{m_l\!+\!k_\upsilon\beta_\upsilon m_\upsilon s_\upsilon(x)\rho_n r^{\epsilon_n\alpha_{n}}\eta_l (\frac{c}{4\pi f_{u}d})^{\alpha_{l}}}\!)^{m_l}  \big]\nonumber\\ 
&\quad\times P^{\rm UAV}_n(\!\sqrt{\!r^2\!-\!a_{u}^2})\!\frac{2r}{{\cal R}^2} d\! \cdot\! P^{\rm UAV}_l(\!\sqrt{d^2-a_{u}^2})\mathrm{d}r\mathrm{d}d\blue{\Bigg)}\nonumber\\
&\times\! \exp\blue{\Bigg(}\!-2\pi\lambda_{uav}\!\!\int_{a_{u}}^{\infty}\!\!\!\int_{a_{u}}^{\sqrt{a_{u}^2+{\cal R}^2}}\nonumber\\
&\quad\big[1\!\!-\!(\!\frac{m_n}{m_n\!+\!k_\upsilon\beta_\upsilon m_\upsilon s_\upsilon(x)\rho_l r^{\epsilon_l\alpha_{l}}\eta_n (\frac{c}{4\pi f_{u}d})^{\alpha_{n}}}\!)^{m_n} \big]\nonumber\\
&\quad\times P^{\rm UAV}_l(\!\sqrt{\!r^2\!-\!a_{u}^2})\frac{2r}{{\cal R}^2} d \!\cdot\! P^{\rm UAV}_n(\!\sqrt{d^2-a_{u}^2})\mathrm{d}r\mathrm{d}d\blue{\Bigg)}\nonumber\\
&\times\! \exp\blue{\Bigg(}\!-2\pi\lambda_{uav}\!\!\int_{a_{u}}^{\infty}\!\!\!\int_{a_{u}}^{\sqrt{a_{u}^2+{\cal R}^2}}\nonumber\\
&\quad\big[1\!\!-\!(\!\frac{m_n}{m_n\!+\!k_\upsilon\beta_\upsilon m_\upsilon s_\upsilon(x)\rho_n r^{\epsilon_n\alpha_{n}}\eta_n(\frac{c}{4\pi f_{u}d})^{\alpha_{n}}}\!)^{m_n}\big]\nonumber\\
&\quad\times P^{\rm UAV}_n(\!\sqrt{\!r^2\!-\!a_{u}^2})\frac{2r}{{\cal R}^2} d \!\cdot\! P^{\rm UAV}_n(\!\sqrt{d^2-a_{u}^2})\mathrm{d}r\mathrm{d}d\blue{\Bigg)}, \nonumber\\
&\qquad\qquad\qquad\qquad\qquad\qquad\qquad\quad\qquad\qquad \upsilon\in \{l,n\}.
\end{align}

\subsubsection{Uplink Coverage Probability of HAP}
For the UE2HAP uplink, the SNR at the \blue{$h_i$ tier} offloadable serving HAP from the typical UE with task $\mathcal{T}_i$ is given by
\begin{align}
  \mathrm{SNR}_{h}^U =\frac{{p_{ue}}(\frac{c}{4\pi f_{h}})^{\alpha_{h}}R_{ue2h}^{{\alpha_{h}}}{|G_{h}|^2}}{\sigma_{hap}^2},
\end{align}
where $\sigma_{hap}^2$ is the noise power of HAP.

In the lemma below, we provide the coverage probability of HAP uplink.
\begin{lemma}\label{lemma uplink CP HAP}
The uplink coverage probability \blue{when associating with a} HAP, $P_{hap,i}^U$ is
\begin{align}\label{uplink CP HAP}
 &P_{hap,i}^U \!=2\pi\lambda_{hap,i}  \!\!\int_{a_{h}}^{\infty}\!\!\Big[\sum\limits_{j = 1}^{\alpha _{s,h}}\!\!\binom{\alpha _{\!s,h\!}}{\!j\!}\! (-\!1)^{j+1}\!\nonumber\\
 &\times \!\exp(-\frac{j\mu_{s,h} A{x^{{\alpha_{h}} }}}{{\beta _{s,h}}}\!)\Big]x\exp({-\lambda_{hap,i}\pi (x^2-a_{h}^2)})\mathrm{d}x,
\end{align}
where $A=\frac{\tau{\sigma_{hap}^2}}{{p_{ue}}(\frac{c}{4\pi f_{h}})^{\alpha_{h}}}$, ${\alpha _{s,h}} = \frac{{m_{h}{{\left( {2{b_{h}} + \Omega_{h} } \right)}^2}}}{{4m_{h}b_{h}^2 + 4m_{h}{b_{h}}\Omega_{h}  + {\Omega_{h} ^2}}}$, ${\beta _{s,h}} = \frac{{4m_{h}b_{h}^2 + 4m_h{b_{h}}\Omega_{h}  + {\Omega_{h} ^2}}}{{m_{h}\left( {2{b_{h}} + \Omega_{h} } \right)}}$, $\mu_{s,h}=(\alpha_{s,h}!)^{(-\frac{1}{\alpha_{s,h}})}$.
\end{lemma}
\begin{IEEEproof}
See Appendix \ref{proof lemma HAP uplink CP}.
\end{IEEEproof}

\subsubsection{Uplink Coverage Probability of SAT}
For the UE2SAT uplink, the SNR at the \blue{$s_i$ tier} offloadable typical SAT from the typical UE with task $\mathcal{T}_i$ is given by
\begin{align}
  \mathrm{SNR}_{s}^U =\frac{p_{ue}{L_{u}(R_{ue2s})}{|{{G_{s}}} |^2}}{\sigma_{sat}^2},
\end{align}
where $\sigma_{sat}^2$ is the noise power of SAT.

The uplink coverage probability \blue{when associating with a} SAT, $P_{sat,i}^{U}$ is \cite{ma2025stochastic}
\begin{align}
 & P_{sat,i}^{U} =   \frac{w}{{{\theta _c}{r_e}{r_{s}}}}\int_{{a_{s}}}^{{d_{\max }}( {{\theta _c}})}\!\!  \Big( \sum\limits_{j = 1}^{{\alpha _{s,s}}} {\binom{\alpha _{s,s}}{j}} {{\left( { - 1} \right)}^{j + 1}}\nonumber \\
& \times\!\exp ( - \frac{{j\mu_{s,s} Ax^2}}{{{\beta _{s,s}}}}) \Big)\frac{{{x}}}{{\sqrt {1 - {( {\frac{{r_e^2 + r_{s}^2 -x^2}}{{2{r_e}{r_{s}}}}} )^2}} }}\mathrm{d}{x},
\end{align}
where $A\!=\!\frac{\tau\sigma_{sat}^2 }{p_{ue}(\frac{c}{4\pi f_s})^2}$, $w \!=\!1 \!-\! ( \frac{1 + \cos {\theta _c}}{2})^{N_{s,i}\! -\! 1}$, $d_{max}(\theta_c)\!=\!\sqrt{r_e^2\!+\!r_s^2\!-\!2r_er_s\cos\theta_c}$, $\theta_c \!=\! 
\begin{cases}
             \arcsin(\frac{r_s}{r_e}\sin \theta_s)-\theta_s, & \theta_s < \arcsin(\frac{r_e}{r_s})\nonumber\\
             \arccos(\frac{r_e}{r_s}), & \theta_s \geq \arcsin(\frac{r_e}{r_s})
\end{cases}$.

\section{Average Delay}\label{average delay}
According to the service process of tasks in the MEC network, the expected \blue{average round trip} delay equals the sum of transmission time, response time, and propagation time. First, we use the coverage probability to derive the average transmission time. Next, we obtain the arrival rates of SAT, HAP, and UAV to compute the average response time. Additionally, the propagation time can be obtained from the distances between SAT, HAP, UAV, and the UE.

We adopt the Orthogonal Resource Allocation (ORA) scheme \cite{jo2012heterogeneous}, that is, for any server, the same bandwidth is allocated to its served UEs in a round-robin manner. The total bandwidth $W$ are allocated to a typical UE depends on the server's load.

\begin{assumption}\label{assumption-1}
Mean Load. For analytical simplicity, we assume that the load (the number of UEs associated with a server providing the service) is equal to its mean value. 
\end{assumption}
\riotj{Assumption~\ref{assumption-1} is introduced to ensure the analytical tractability of the load related queuing analysis. Since the instantaneous load of each edge server is jointly affected by the random association cell, wireless access reliability, service availability, and task type, directly characterizing its exact distribution and incorporating it into the queuing model would lead to highly coupled and intractable expressions. Therefore, following the approach in \cite{zhang2021computation}, the instantaneous random load is approximated by its mean value to obtain a tractable expression for the average delay.}

The average number of UEs with task ${\cal T}_i$ connected with a \blue{$u_i$ tier} UAV is
\begin{align}
\mathbb{E}[ {N_{{uav,i}}^{ue}} ] =\frac{{{\cal A}_{u_i}}\lambda_{ue}\lambda_{uav}q_i\chi_{u}}{\lambda_{uavq,i}}={{\cal A}_{u_i}}\lambda_{ue},
\end{align}
{where {$ {\cal A}_{u_i}$} is the association probability that a UE with task ${\cal T}_i$ connects \blue{to} its cluster \blue{$u_i$ tier} UAV, when the center \blue{$u_i$ tier} UAV is available.}

The average number of UEs with task ${\cal T}_i$ connected with a \blue{$h_i$ tier} HAP is
\begin{align}
\mathbb{E}[ {N_{{hap,i}}^{ue}} ] &= 1 \!+\! \frac{{1.28{\lambda _{ue,i}}{{\cal A}_{h_i}}}}{{{\lambda _{{hapq,i}}}}} =  1 \!+\! \frac{{1.28{\lambda _{ue}}\lambda _{{uav}}q_i{{\cal A}_{h_i}}}}{{{\lambda _{{hapq,i}}}}}.
\end{align}

The average number of UEs with task ${\cal T}_i$ connected with a \blue{$s_i$ tier} SAT is approximated as follows \cite{singh2013offloading}
\begin{align}
\mathbb{E}[ {N_{{sat,i}}^{ue}} ] &= 1 \!+\! \frac{{1.28{\lambda _{ue,i}}{{\cal A}_{{s_i}}}}}{{{\lambda _{{satq,i}}}}} = 1 \!+\! \frac{{1.28{\lambda _{ue}}\lambda _{{uav}}q_i{{\cal A}_{s_i}}}}{{{\lambda _{{satq,i}}}}},
\end{align}
where ${\lambda _{{satq,i}}} = {{{N_{sq,i}}}}/{(4\pi r_s^2)}$.

The total bandwidth $W$ is allocated to the typical UE based \blue{on} the number of UEs associated \blue{with its} serving edge servers. The bandwidth obtained by a typical UE is given by
\begin{align}
\begin{cases} 
W^{ue}_{uav,i} = \frac{W}{N^{ue}_{uav,i}}, & \text{UE connected to UAV} \\
W^{ue}_{hap,i} = \frac{W}{N^{ue}_{hap,i}}, & \text{UE connected to HAP} \\
W^{ue}_{sat,i} = \frac{W}{N^{ue}_{sat,i}}, &  \text{UE connected {to} SAT} 
\end{cases}.
\end{align}

The condition for successful offloading is that the SINR/SNR exceeds a given threshold $\tau$, which is constrained by network connectivity \cite{ko2018wireless}. The average downlink transmission rate of the UE with task ${\cal T}_i$ connected to the \blue{$s_i$ tier} offloadable SAT is $\mathbb{E}[{W_{sat,i}^{ue}}{\log _2}(\tau \! +\! 1)\mathbb{P}({\rm SNR}_{{s}}^D > \tau )] \!=\! {W_{sat,i}^{ue}}{\log _2}(\tau \! +\! 1)P_{{{sat},i}}^D $, and the average uplink transmission rate is $\mathbb{E}[{W_{sat,i}^{ue}}{\log _2}(\tau \! +\! 1)\mathbb{P}({\rm SNR}_{{s}}^U > \tau )]\!=\!{W_{sat,i}^{ue}}{\log _2}(\tau  + 1)P_{{sat,i}}^U $. Similarly, the average downlink transmission rate of the UE with task ${\cal T}_i$ connected to the \blue{$h_i$ tier} offloadable HAP is ${W_{hap,i}^{ue}}{\log _2}(\tau \! +\! 1)P_{{hap,i}}^D $, and the average uplink transmission rate is ${W_{hap,i}^{ue}}{\log _2}(\tau  + 1)P_{{hap,i}}^U $. The average downlink transmission rate of the UE with task ${\cal T}_i$ connected to the \blue{$u_i$ tier} offloadable UAV is ${W_{uav,i}^{ue}}{\log _2}(\tau \! +\! 1)P_{{uav,i}}^D $, and the average uplink transmission rate is ${W_{uav,i}^{ue}}{\log _2}(\tau  + 1)P_{{uav,i}}^U $. 

For the task ${\cal T}_i$ with output data size ${\cal D}_i^d$, the average downlink transmission time is
\begin{align}
\begin{cases}
  T_{s_i}^d(\tau)=\frac{{\cal D}_i^d}{P_{{sat,i}}^{D}W^{ue}_{sat,i} \log_2(\tau+1)}, & \text{SAT-UE}\\
  T_{h_i}^d(\tau)=\frac{{\cal D}_i^d}{P_{hap,i}^DW^{ue}_{hap,i}\log_2(\tau+1)}, & \text{HAP-UE}\\
  T_{u_i}^d(\tau)=\frac{{\cal D}_i^d}{P_{{uav,i}}^DW^{ue}_{uav,i} \log_2(\tau+1)}, & \text{UAV-UE}
\end{cases}.
\end{align}

For the task ${\cal T}_i$ with input data size ${\cal D}_i^u$, the average uplink transmission time is
\begin{align}
\begin{cases}
  T_{s_i}^u(\tau)=\frac{{\cal D}_i^u}{P_{{sat,i}}^{U}W^{ue}_{sat,i} \log_2(\tau+1)}, & \text{SAT-UE}\\
  T_{h_i}^u(\tau)=\frac{{\cal D}_i^u}{P_{hap,i}^UW^{ue}_{hap,i}\log_2(\tau+1)}, & \text{HAP-UE}\\
    T_{u_i}^u(\tau)=\frac{{\cal D}_i^u}{P_{{uav,i}}^{U}W^{ue}_{uav,i} \log_2(\tau+1)}, & \text{UAV-UE}
\end{cases}.
\end{align}

\blue{The arrival rate of task ${\cal T}_i$ at the UAV, HAP and SAT are respectively determined as}
\begin{align}
{\Lambda _{u,i}} = {{\cal A}_{u_i}}{\lambda _{ue}}q_iP_{{uav},i}^U,
\end{align}

\begin{equation}
{\Lambda _{h,i}} =\frac{{{{\cal A}_{h_i}}{\lambda _{uav}}{\lambda _{ue}}{q_i}P_{{hap},i}^U}}{{{\lambda _{{hapq},i}}}},
\end{equation}

\begin{align}
{\Lambda _{s,i}} \!=\! \frac{{{{\cal A}_{ s_i}}{\lambda_{ue,total}}{q_i}P_{{sat},i}^U}}{{{\lambda _{{satq},i}}}}\!=\!\frac{{{{\cal A}_{ s_i}}{\lambda _{uav}}{\lambda _{ue}}{q_i}P_{{{sat},i}}^U}}{{{\lambda _{{satq},i}}}}.
\end{align}

The response time is the time a task spends being computed and processed on the edge server, which includes the waiting time and the service time. The average response time can be calculated using queuing theory.



\blue{According to \cite{kleinrock1975queue}, the average response times at the \blue{$u_i$ tier} UAV, \blue{$h_i$ tier} HAP and \blue{$s_i$ tier} SAT are respectively given by}
\begin{align}
T_{u_i}^r= \frac{{{{\bar Q}_{u,i}}}}{{\Lambda _{u,i}(1 - {\delta _{u,i}})}},
\end{align}
where ${{\bar Q}_{u,i}} = \frac{{{\varrho_{u,i}}(1 - ({{{\cal N}}_u} + 1)\varrho_{u,i}^{{{{\cal N}}_u}} + {{{\cal N}}_u}\varrho_{u,i}^{{{{\cal N}}_u}+1})}}{{(1 - {\varrho_{u,i}})(1 - \varrho_{u,i}^{{{{\cal N}}_u} + 1})}}$, ${\delta _{u,i}} = \frac{{\varrho_{u,i}^{{{{\cal N}}_u}}}}{{\sum\limits_{n = 0}^{{{\cal N}}_u} {\varrho_{u,i}^n} }}$, $\varrho_{u,i}=\frac{\Lambda_{u,i}}{\mu_{u}^i}$,
\begin{align}
T_{h_i}^r= \frac{{{{\bar Q}_{h,i}}}}{{\Lambda _{h,i}(1 - {\delta _{h,i}})}},
\end{align}
where ${{\bar Q}_{h,i}} = \frac{{{\varrho_{h,i}}(1 - ({{{\cal N}}_h} + 1)\varrho_{h,i}^{{{{\cal N}}_h}} + {{{\cal N}}_h}\varrho_{h,i}^{{{{\cal N}}_h}+1})}}{{(1 - {\varrho_{h,i}})(1 - \varrho_{h,i}^{{{{\cal N}}_h} + 1})}}$, ${\delta _{h,i}} = \frac{{\varrho_{h,i}^{{{{\cal N}}_h}}}}{{\sum\limits_{n = 0}^{{{\cal N}}_h} {\varrho_{h,i}^n} }}$, $\varrho_{h,i}=\frac{\Lambda_{h,i}}{\mu_{h}^i}$,
\begin{align}
T_{s_i}^r= \frac{{{{\bar Q}_{s,i}}}}{{\Lambda _{s,i}(1 - {\delta _{s,i}})}},
\end{align}
where ${{\bar Q}_{s,i}} = \frac{{{\varrho_{s,i}}(1 - ({{{\cal N}}_s} + 1)\varrho_{s,i}^{{{{\cal N}}_s}} + {{{\cal N}}_s}\varrho_{s,i}^{{{{\cal N}}_s}+1})}}{{(1 - {\varrho_{s,i}})(1 - \varrho_{s,i}^{{{{\cal N}}_s} + 1})}}$, ${\delta _{s,i}} = \frac{{\varrho_{s,i}^{{{{\cal N}}_s}}}}{{\sum\limits_{n = 0}^{{{\cal N}}_s} {\varrho_{s,i}^n} }}$, $\varrho_{s,i}=\frac{\Lambda_{s,i}}{\mu_{s}^i}$.

The average delay of the typical UE with task ${\cal T}_i$ is
\begin{align}
 {T}_{avg}^i(\tau)=&{\cal A}_{s_i}(T_{s_i}^r\!+\!T_{s_i}^d(\tau)\!+\!T_{s_i}^u(\tau)\!+\!\frac{2a_s}{c})\nonumber\\
 &\!+\!{\cal A}_{h_i}(T_{h_i}^r\!+\!T_{h_i}^d(\tau)\!+\!T_{h_i}^u(\tau)\!+\!\frac{2a_{h}}{c})\nonumber\\
 &\!+\!{\cal A}_{u_i}(T_{u_i}^r\!+\!T_{u_i}^d(\tau)\!+\!T_{u_i}^u(\tau)\!+\!\frac{2a_{u}}{c}),
 \label{delay total}
\end{align}
where $\frac{a_s}{c}$, $\frac{a_{h}}{c}$ and $\frac{a_{u}}{c}$ are the propagation delay of SAT, HAP, and UAV, respectively.

\begin{remark}
The \eqref{delay total} is simplified as follows
\begin{align}\label{delay_total_simplify}
&{T}_{avg}^i(\!\tau\!)={\cal A}_{s_i}\!(T_{s_i}^r\!\!+\!\!T_{s_i}^d(\!\tau\!)\!+\!\!T_{s_i}^u(\!\tau\!)\!+\!\frac{2a_s}{c})\nonumber\\
 &\!\!+\!\!{\cal A}_{h_i}\!(T_{h_i}^r\!\!\!+\!\!T_{h_i}^d\!(\!\tau\!)\!\!+\!\!T_{h_i}^u\!(\!\tau\!)\!\!+\!\!\frac{2a_{h}}{c})\!\!+\!\!{\cal A}_{u_i}\!(T_{u_i}^r\!\!\!+\!\!T_{u_i}^d\!(\!\tau\!)\!+\!\!T_{u_i}^u\!(\!\tau\!)\!+\!\frac{2a_{u}}{c}\!)\nonumber\\
 &={\cal A}_{s_i}(T_{s_i}^d(\!\tau\!)\!\!+\!\!T_{s_i}^u(\!\tau\!)\!\!+\!\!\frac{2a_s}{c}\!)\!+\!{\cal A}_{s_i}T_{s_i}^r\!\!+\!\!{\cal A}_{h_i}(T_{h_i}^d(\!\tau\!)\!+\!T_{h_i}^u(\!\tau\!)\!\nonumber\\
 &\!+\!\frac{2a_{h}}{c})\!+\!{\cal A}_{h_i}T_{h_i}^r\!+\!{\cal A}_{u_i}(T_{u_i}^d(\!\tau\!)\!+\!T_{u_i}^u(\!\tau\!)\!+\!\frac{2a_{u}}{c})\!\!+\!{\cal A}_{u_i}T_{u_i}^r\nonumber\\
 &={\cal A}_{s_i}\!(T_{s_i}^d(\!\tau\!)\!+\!T_{s_i}^u(\!\tau\!)\!+\!\frac{2a_s}{c})\!+\!\frac{{\bar Q}_{s,i}{\lambda _{{satq},i}}}{(1\!-\!{\delta _{s,i}}){\lambda _{uav}}{\lambda _{ue}}{q_i}P_{{{sat},i}}^U}\nonumber\\
 &+\!{\cal A}_{h_i}\!(T_{h_i}^d(\!\tau\!)\!+\!T_{h_i}^u(\!\tau\!)\!+\!\frac{2a_{h}}{c}\!)\!+\!\frac{{\bar Q}_{h,i}\lambda _{{hapq},i}}{(1\! -\! {\delta _{h,i}}){\lambda _{uav}}{\lambda _{ue}}{q_i}P_{{{hap},i}}^U}\nonumber\\
 &+\!{\cal A}_{u_i}\!(T_{u_i}^d(\!\tau\!)\!+\!T_{u_i}^u(\!\tau\!)\!+\!\frac{2a_{u}}{c}\!)\!+\!\frac{{\bar Q}_{u,i}}{(1 \!-\! {\delta _{u,i}}){\lambda _{ue}}q_iP_{{uav},i}^U}.
\end{align}
\end{remark}

\section{Numerical Analysis and Simulation}\label{numerical analysis and simulation}
\riotj{In this section, we analyze the delay performance of SAGI-MEC networks. The average delay reflects the effects of wireless access reliability, task offloading and computation service processes, task and service diversity, and heterogeneous computing capabilities of edge nodes.} By investigating the effect of different parameters on system performance, we try to reveal some insights. Simulation and analysis are performed using MATLAB R2020b. We assume that there are 4 types of tasks, each UE \blue{generates} each type of task with equal probability, and the probability that the edge \red{node has} a certain type of service is also equal. Unless otherwise stated, the parameter values for the simulation follow those in Table~\ref{value of parameters}, and most of the parameter values used are consistent with literature \cite{qin2023downlink, xu2023space, wang2022ultra, kirik2023inter, wang2024ultra, alzenad2019coverage, loo1985statistical, choi2024analysis, gil1951note}. \riotj{The compensation factors $\epsilon_l$ and $\epsilon_n$ take the maximum feasible values satisfying the maximum transmit power constraint according to \eqref{maxmin power UAV uplink}.} Other parameters and values are explicitly mentioned when used. In this paper, during a time slot, \iotj{all edge nodes} are considered to be in a stationary state and can provide uninterrupted services for UEs within \red{their} coverage area.

\begin{table}[ht]
\centering
\caption{The value of parameters.}
\scalebox{0.85}{
\begin{tabular}{c|c}
\hline
\textbf{Notation}   & \textbf{Value}    \\\hline
$p_{u}$, $p_h$, $ p_s$, $p_{ue}$  & 23 dBm, 45 dBm, 60 dBm, 23 dBm \\\hline
 $\sigma_{uav}^2$, $\sigma_{hap}^2$, $\sigma_{sat}^2$, $\sigma_{m}^2$  & -60 dBm, -145 dBm, -174 dBm, -98dBm  \\\hline
$f_u$, $f_h$, $f_s$   &2 GHz, 28 GHz, 40 GHz \\\hline
 $a_u$, $a_h$, $a_s$  & 100 m, 20 km, 600 km  \\\hline
$\chi_{u}$   & 0.2 \\\hline
 $\lambda_{hap}$, $\lambda_{uav}$ & $10^{-1}\ \mathrm{ points/km^2}$, $2\ \mathrm{points/km^2}$\\\hline
$B_u$, $B_h$, $B_s$   & 1, 1, 1 \\\hline
$\alpha_n$, $\alpha_l$, $\alpha_h$   & 3, 2.1, 2.3\\\hline
$\eta_n$, $\eta_l$   & 0.01, 1 \\\hline
$p_\riotj{t}$   &  2 W     \\ \hline
$\mathrm{SR}( {\Omega_H ,{b_H},m_H})$    & $\mathrm{SR}({1.29,0.158,19.4})$ \\ \hline
$m_l$, $m_n$  & 1, 3 \\ \hline
${\cal N}_u$,  ${\cal N}_h$,  ${\cal N}_s$     &  4, 8, 4   \\ \hline
$\rho_l$, $\rho_n$   &  0.01 W, 0.01 W\\ \hline
$(e_1, e_2)$              & \makecell{(4.88, 0.43) suburban environment \\  (27, 0.08) highrise urban environment} \\ \hline
 $r_e$    & $6371$~km  \\ \hline
 $\theta_s$      &$\frac{8}{18}\pi$ \\ \hline
 $\tau $  &  $0$ dB \\ \hline
${\cal D}_i^{u}; {\cal D}_i^{d}$         &  $\{5~\rm{KB},~5~\rm{MB} \}$; $\{3~\rm{KB},~3~\rm{MB} \}$     \\ \hline
$F_u$, $F_h$, $F_s$    &  1~GHz, 4~GHz, 4~GHz \\ \hline
$\mathcal{L}_u$, $\mathcal{L}_h$, $\mathcal{L}_s$  & 400~Mcycles, 800~Mcycles, 400~Mcycles\\ \hline
$W$      & 500 MHz \\ \hline
 $q_i$   & $0.25$\\ \hline
\end{tabular}
}
\label{value of parameters}
\end{table}

\begin{figure}[h]
    \centering
    \includegraphics[width=0.85\linewidth]{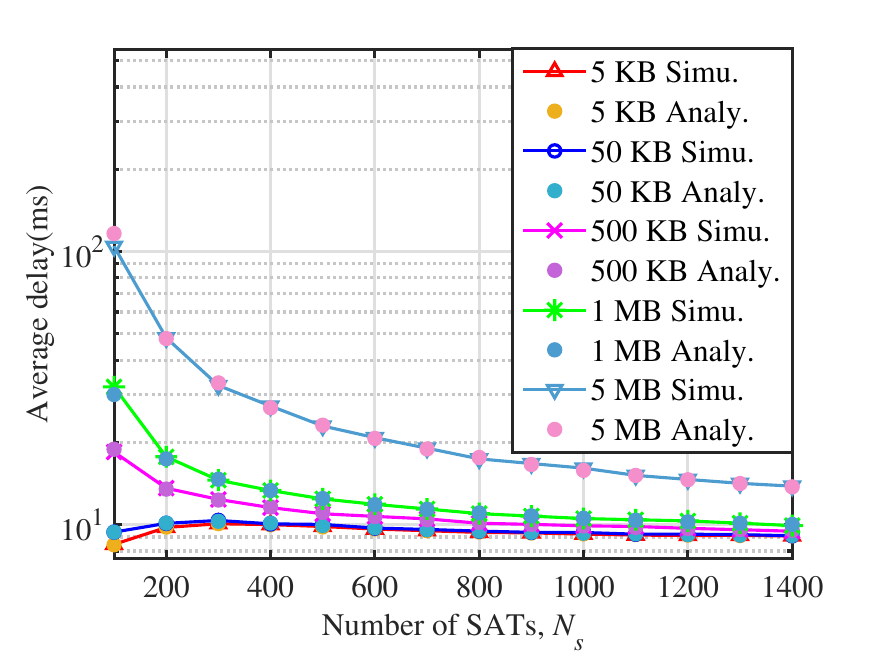}
    \caption{Effect of data size under suburban scenario.}
     \label{figure13-result}
\end{figure}

\begin{figure}[h]
    \centering
    \includegraphics[width=0.85\linewidth]{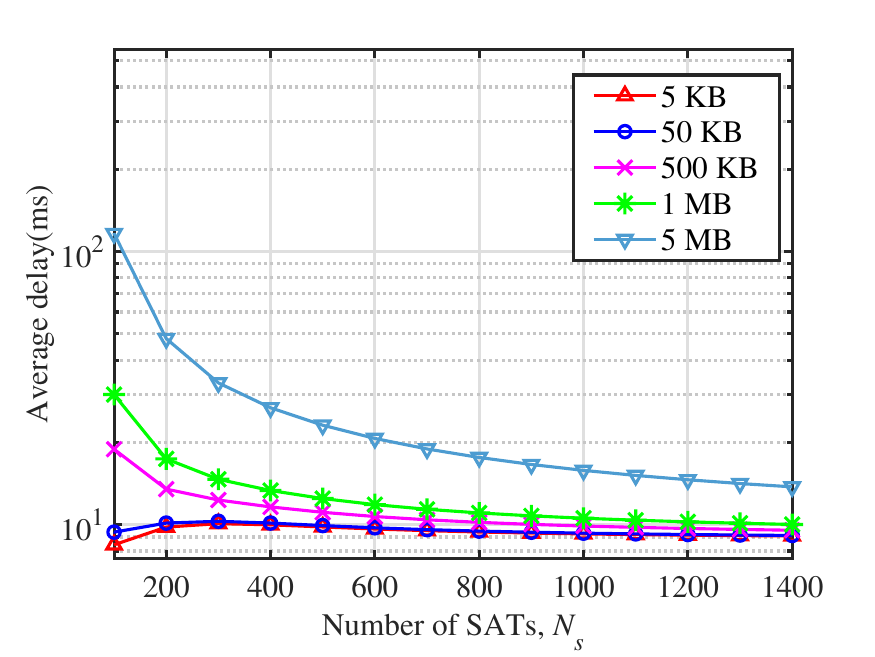}
\caption{Effect of data size under highrise urban scenario.}
 \label{figure14-result}
\end{figure}


Fig. \ref{figure13-result} and Fig.~\ref{figure14-result} depict the impact of \red{varying task data sizes}  on average delay in suburban and highrise urban environments, respectively. \riotj{In Fig.~\ref{figure13-result}, the solid lines represent the simulation results, and the marked points denote the analytical results. The close agreement between the analytical and simulation results validates the accuracy of the derived expressions. It also indicates that introducing the SR fading approximation into the analytical framework does not noticeably affect the accuracy or main trends of the average delay results. The derived analytical expressions establish a mapping between network parameters and average delay, thereby providing a parameterized and interpretable characterization of the delay performance. The simulation results are used to verify the accuracy of the analytical results and show the corresponding system-level performance trends. Based on this validation in Fig.~\ref{figure13-result}, the following results focus on the variation trends of average delay under different network parameters and further analyze the impact of key network parameters on delay performance.} The results show that in both environments, the effect of data size on delay follows a similar pattern, and the average delay variation trends are consistent across different scenarios. This indicates that in a multi-tier heterogeneous SAGI-MEC network, the environment of UEs has minimal impact on \blue{delay variation trend}, thus a heterogeneous MEC network exhibits strong adaptability and can effectively mitigate the impact of environmental changes on average delay. Subsequently, we take the suburban scenario as an example to conduct performance analysis. At the data size of 5 KB, the average delay first increases with the number of SATs, then decreases, and finally stabilizes. As the data size grows, the average \blue{delay} exhibits an abrupt decrease, followed by a \red{gradual decline and eventual stabilization}. When data sizes are small, propagation delay is the dominant factor influencing the system average delay. However, as data size increases, transmission delay and response time become the primary determinants of average delay. Consequently, for tasks with \red{small} data sizes, the altitude of \red{spatial} edge nodes is a critical factor. In contrast, for tasks with large data sizes, the altitudes of edge nodes in each tier have a less significant impact. Instead, the overall performance of edge nodes across all \red{tiers} becomes more influential. Since the data size per time slot cannot be excessively large, system design must incorporate careful analysis of delay performance tailored to specific application scenarios.

\begin{figure}[h]
    \centering
    \includegraphics[width=0.85\linewidth]{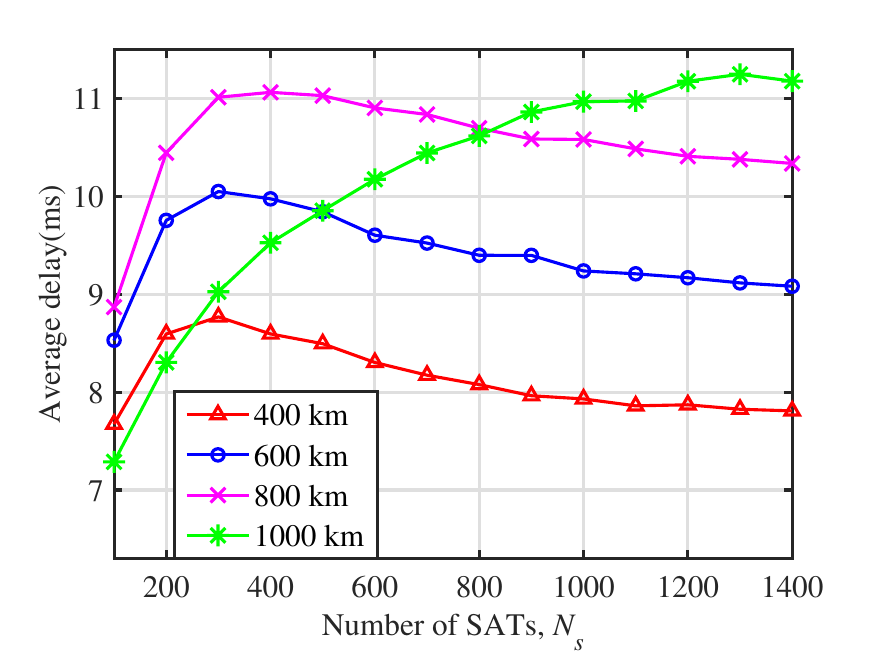}
    \caption{Effect of \blue{the altitude of SATs $a_s$} with 5 KB.}
     \label{figure1-result}
\end{figure}

Fig. \ref{figure1-result} illustrates the impact of the number of SATs and SAT altitude on average delay when the task data size is 5 KB in the suburban scenario. When the data size is relatively small, the transmission delay and response time are relatively short, and thus the \red{propagation} delay becomes a main factor affecting the total delay. As a result, the variation of system delay is largely influenced by the distance between the SAT and the ground UE. For the cases of SAT altitudes of 400 km, 600 km, and 800 km, the delay decreases correspondingly as the SAT altitude decreases. A common trend in these three cases is that the delay first increases and then decreases with the increase in the number of SATs. When the number of SATs is small, the coverage performance of the SAT is weak and the association probability of the SAT is low. In this case, the UE could be associated with a HAP or a UAV, and \riotj{because their altitudes are lower than that of the SAT, the delay can be partially compensated by associating with the HAP or UAV.} The initial increase in delay is due to the increased association probability of the SAT, but the coverage probability of the SAT is still insufficient. As the number of SATs continues to increase, the association probability of the SAT reaches a limit and remains nearly constant, while the coverage probability of the SAT keeps increasing and eventually stabilizes. Therefore, after a certain number of SATs is reached, the delay shows a downward trend and eventually stabilizes. However, the situation at an altitude of 1000 km is relatively special. The delay increases with the increasing number of SATs. This is because when there are very few SATs, HAPs and UAVs provide services to the UE \iotj{to make up for the insufficient SAT coverage. \riotj{Nevertheless, this compensation mainly works when the SAT association probability is low.}} As the number of SATs increases, the association probability of the SAT increases. However, the excessive altitude of the SAT increases the propagation delay, so the delay shows an upward trend. In summary, when the propagation delay dominates the total delay, the lower the SAT altitude, the smaller the total system delay and the better the performance.


\begin{figure}[h]
    \centering
    \includegraphics[width=0.85\linewidth]{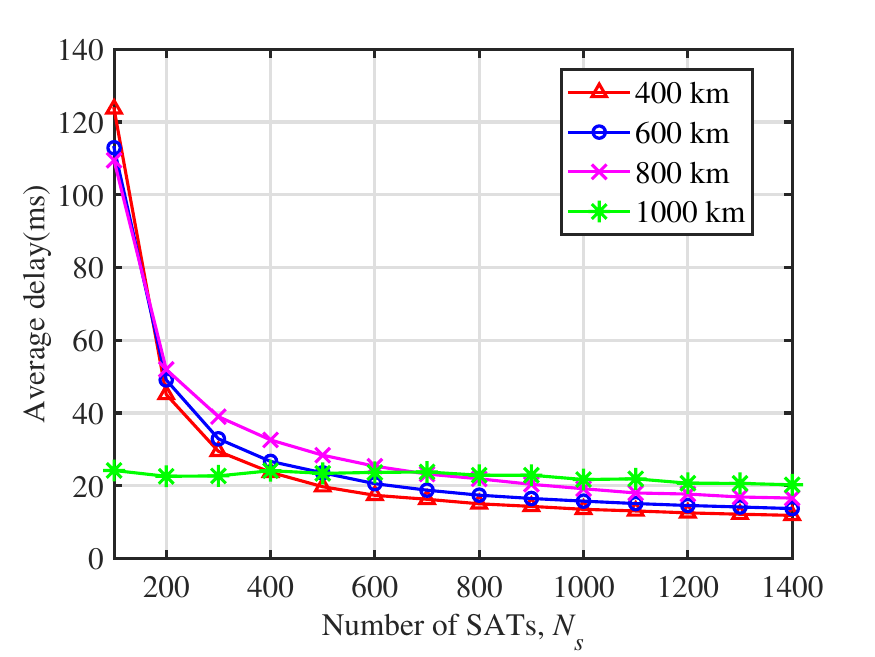}
    \caption{Effect of \blue{the altitude of SATs $a_s$} with 5 MB.}
     \label{figure3-result}
\end{figure}


Fig. \ref{figure3-result} investigates the impact of the number of SATs and SAT altitude on average delay when the data size is 5 MB in the suburban scenario. When data size increases, the transmission delay exceeds the propagation delay, becoming the dominant factor that affects total delay. It is observed that with a limited number of SATs, higher SAT \red{altitudes correspond} to a reduced system average delay. This phenomenon occurs because the higher the SAT altitude, the lower the probability of association between the UE and the SAT. In such cases, the UE can enhance the delay performance by associating with a HAP or \red{a} UAV, thereby compensating for the performance limitation of the SAT. Furthermore, as the number of SATs increases, the coverage performance of SATs improves, making SAT association more advantageous and leading to a decrease in \red{the total system  average delay}. When the number of SATs reaches a certain level, the system performance stabilizes with no significant further changes. At this point, lower SAT altitudes correspond to smaller average delays, since reducing the SAT altitude helps increase its coverage probability.

\begin{figure}[h]
    \centering
    \includegraphics[width=0.8\linewidth]{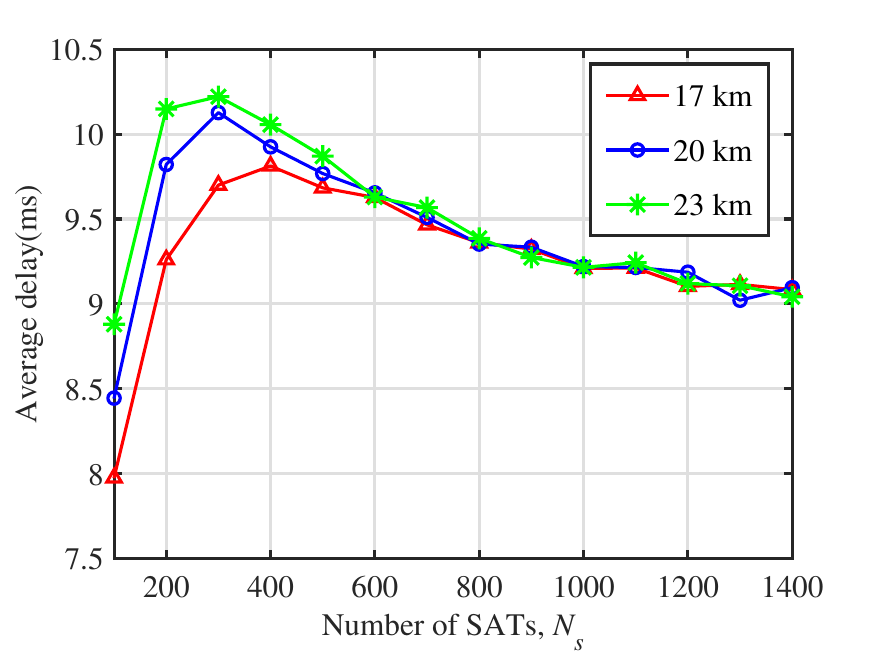}
    \caption{Effect of \blue{the altitude of HAPs $a_h$} with 5 KB.}
     \label{figure5-result}
\end{figure}

Fig. \ref{figure5-result} studies the impact of the HAP altitude on average delay as the number of SATs increases, when the SAT altitude is 600 km and the data size is 5 KB. When the data size is small, both transmission and response times are relatively short. \red{Thus, the propagation} delay \red{is} the dominant factor influencing the total average delay. With a limited number of SATs, the HAP altitude significantly impacts the average delay. This is because insufficient SAT coverage renders HAP performance crucial for enhancing system performance. The HAP altitude affects both its coverage and propagation delay. As the HAP altitude increases, the average delay increases as well. Once the number of SATs reaches a certain level, the average delay stabilizes across different HAP altitudes, no longer being influenced by the HAP altitude or the number of SATs. In summary, for small data sizes, lower HAP altitudes result in better average delay performance when \red{the number of SATs} is \red{small}. However, as the number of SATs increases, the average delay becomes unaffected by the HAP altitude.

\begin{figure}[h]
    \centering
    \includegraphics[width=0.8\linewidth]{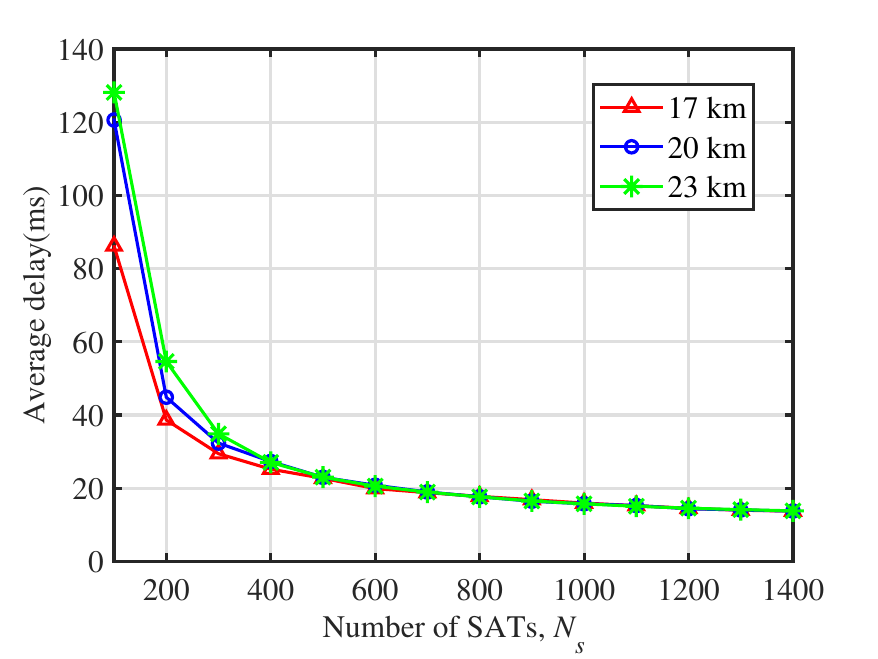}
    \caption{Effect of \blue{the altitude of HAPs $a_h$} with 5 MB.}
     \label{figure7-result}
\end{figure}

Fig. \ref{figure7-result} depicts the impact of the HAP altitude on average delay as the number of SATs increases, when the data size is 5 MB. When the data size is large, the transmission delay, which exceeds the propagation delay, becomes the primary factor influencing the total delay. As the number of SATs gradually increases, the average delay across all HAP altitudes shows a downward trend and eventually reaches a stable state. When there are few SATs, reducing the HAP altitude can decrease the average delay, which is attributed to the improved coverage performance of HAPs. As the number of SATs increases, \red{the} average delay is no longer affected by HAP altitude. Thus, for networks with large data sizes and a limited number of SATs, decreasing the HAP altitude \iotj{emerges as a cost-effective strategy to \red{reduce} average delay without compromising network performance.}

\begin{figure}[h]
    \centering
    \includegraphics[width=0.85\linewidth]{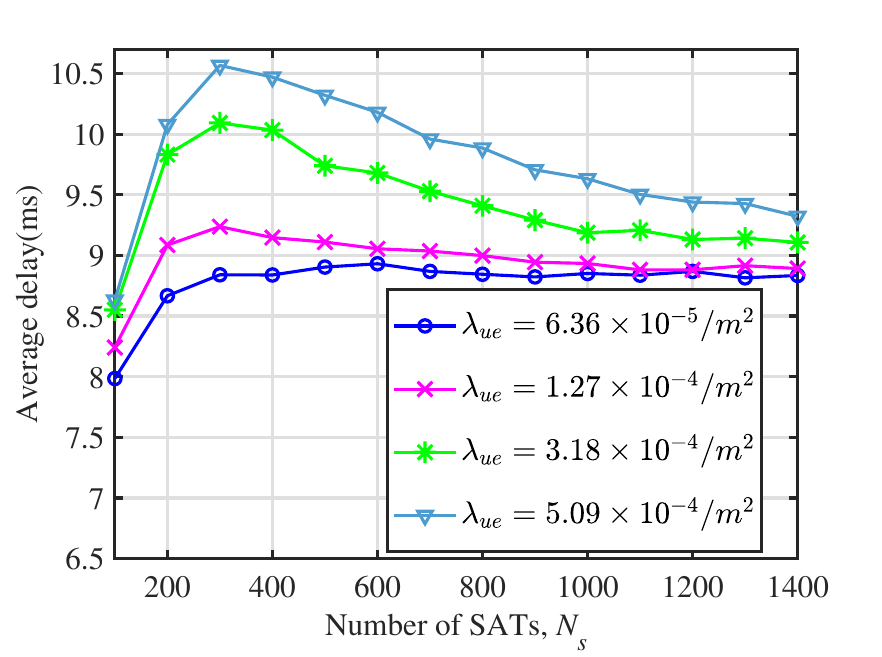}
    \caption{Effect of $\lambda_{ue}$ with 5 KB.}
     \label{figure9-result}
\end{figure}

Fig. \ref{figure9-result} portrays the relationship between the average delay and the UE density when the data size is 5 KB. The result shows that the average delay increases gradually as the UE density rises. This is because more UEs introduce additional interference and simultaneously \red{increase} the load on edge nodes, thereby \red{degrading} the delay performance. When the number of SATs is increased, the average delay across different UE densities initially rises, subsequently declines, and ultimately stabilizes. \iotj{Therefore, considering deployment costs, sparse UE regions do not require extensive SAT deployment, \red{while still ensuring} satisfactory network performance.}

\begin{figure}[h]
    \centering
    \includegraphics[width=0.85\linewidth]{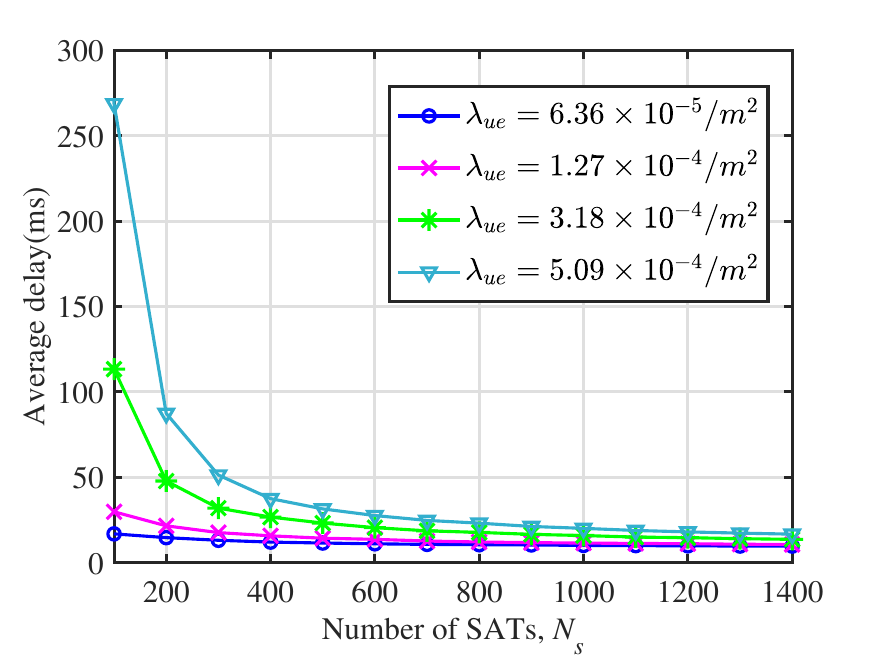}
    \caption{Effect of $\lambda_{ue}$ with 5 MB.}
     \label{figure11-result}
\end{figure}

Fig. \ref{figure11-result} shows how the average delay changes with the density of UEs \red{at the} data size of 5 MB. As the UE density increases, the average delay gradually rises. Moreover, as the number of SATs increases, the average delay decreases across different UE densities and eventually stabilizes. This is because the computing capacity and coverage range of edge nodes are limited, and as the UE density continues to increase, \riotj{the load imposed on edge nodes becomes heavier, making it more difficult for the network to} maintain the quality of service for UEs. The increase in the number of SAT edge nodes enhances the coverage and service capabilities of SATs for UEs, thus reducing the average delay. We also observe that when the number of SATs reaches a certain scale, the delay curves under different UE densities become closer, indicating that sufficient SAT deployment can mitigate the impact of UE density on delay performance.



\section{Conclusion}\label{conclusion}
In this work, we investigated the SAGI-MEC network to characterize and improve the delay performance of services provided to UEs. Using stochastic geometry, we established an analytical framework for this large-scale, multi-tier heterogeneous SAGI-MEC network. \iotj{Considering the coupling between communication and computing,} we derived closed-form expressions for the association probability and coverage probability across different spatial edge tiers. \iotj{By combining stochastic geometry with queuing theory,} we derived the analytical expression for the average delay. Monte Carlo simulations validated the theoretical results. We investigated the specific impact of data size, environmental conditions, SAT altitude, the number of SATs, HAP altitude, and UE density on the average delay performance. \iotj{The results reveal that data size would affect the delay variation trend, and changing the deployment of different edge nodes would affect the delay performance, while environmental factors have a negligible impact on performance trends. These insights could provide valuable guidance for network design and application. The derived performance expressions can be used as performance benchmarks, facilitating further optimization efforts for the SAGI-MEC network.} \iotjmr{In future work, the proposed analytical framework can be further extended to investigate the delay performance of cross-tier cooperative SAGI-MEC networks by considering inter-tier cooperative transmission, and to further characterize the impacts of spectrum resource allocation and sharing plan, sidelobe interference, and beam-misalignment effects on network performance.}




\appendices
\section{Proof of Lemma \ref{lemma UAV downlink cp}}\label{proof lemma downlink CP UAV}
To solve for $P_{uav,i}^D$, we first obtain the conditional LoS and NLoS coverage probabilities $P_{luav,i}^{D}(x)$ and $P_{nluav,i}^{D}(x)$ for a given distance $x$ between the serving UAV and the typical UE.
\begin{equation}
\scalebox{0.9}{$
\begin{aligned}
 & P_{luav,i}^{D}(x) = \mathbb{P}(\mathrm{SINR}_{u,l}^D >\tau \mid \mathrm{UE\ with\ task\ {\cal T}_i}, \ R_{l2ue}=x) \\
& = \mathbb{P}(\frac{{p_{u}}\eta_l(\frac{c}{4\pi f_{u}})^{\alpha _{l}}R_{l2ue}^{ - {\alpha _{l}}}{G_{l}}}{\sigma_m^2+{\cal I}_{\rm agg}^ {\rm UAV2UE}}>\tau | \mathrm{UE\ with\ task\ {\cal T}_i}, \ R_{l2ue}=x) \\
&=\mathbb{E}_{\{G_{l},{\cal I}_{\rm agg}^ {\rm UAV2UE}\}}\![\mathbb{P}({G_{l}}\!>\!\!\frac{\tau x^{\alpha_{l}}}{{p_{u}}\eta_l(\frac{c}{4\pi f_{u}})^{\alpha _{l}}}(\sigma_m^2\!+\!{\cal I}_{\rm agg}^ {\rm UAV2UE}))] \\
& \mathop  = \limits^{(a)}  \mathbb{E}_{{\cal I}_{\rm agg}^ {\rm UAV2UE}}\Big[1-\frac{\Gamma_l(m_l,m_l\frac{\tau x^{\alpha _{l}}}{{p_{u}}\eta_l(\frac{c}{4\pi f_{u}})^{\alpha _{l}}}(\sigma_m^2+{\cal I}_{\rm agg}^ {\rm UAV2UE}))}{\Gamma(m_l)}\Big]\nonumber \\
&\mathop \approx \limits^{(b)} \mathbb{E}_{{\cal I}_{\rm agg}^ {\rm UAV2UE}}\Big[1-\big[1-\exp(-\frac{\beta_lm_l\tau x^{\alpha _{l}}}{{p_{u}}\eta_l(\frac{c}{4\pi f_{u}})^{\alpha _{l}}}(\sigma_m^2+{\cal I}_{\rm agg}^ {\rm UAV2UE}))\big]^{m_l}\Big]\\
& \mathop  = \limits^{(c)} \mathbb{E}_{{\cal I}_{\rm agg}^ {\rm UAV2UE}}\Big[1-\big[1-\exp(-\mu_l(x)(\sigma_m^2+{\cal I}_{\rm agg}^ {\rm UAV2UE}))\big]^{m_l}\Big]\\
& \mathop  = \limits^{(d)} \mathbb{E}_{{\cal I}_{\rm agg}^ {\rm UAV2UE}}\!\Big[1\!\!-\!\!\big[\!\sum\limits_{{k_l=0}}^{{m_l}} {{( {_{k_l}^{{m_l}}} )}(\!-1)^{k_l}{\exp({\!-{k_l}{\mu_l(x)}{(\sigma_m^2\!\!+\!{\cal I}_{\rm agg}^ {\rm UAV2UE})})}} }\big]\Big] \\
& \mathop  = \limits^{(e)}\mathbb{E}_{{\cal I}_{\rm agg}^ {\rm UAV2UE}}\Big[\sum\limits_{{k_l=1}}^{{m_l}} {\binom{m_l}{k_l}(-1)^{k_l+1}{\exp({-{s_l(x)}}{(\sigma_m^2\!+\!{\cal I}_{\rm agg}^ {\rm UAV2UE})})}}\Big] \\
& =\sum\limits_{k_l=1}^{m_l} \binom{m_l}{k_l}(-1)^{k_l+1}{\exp({-{s_l(x)}}{\sigma_m^2})} \\
&\quad\times\!\mathbb{E}_{{\cal I}_{\rm agg}^ {\rm UAV2UE}}\Big[{\exp({-{s_l(x)}}{{\cal I}_{\rm agg}^ {\rm UAV2UE}})}\Big] \\
& =\sum\limits_{k_l=1}^{m_l}\! {\binom{m_l}{k_l}}(\!-1\!)^{k_l\!+\!1}{\exp({\!-{s_l(x)}}{\sigma_m^2}\!)}\mathcal{L}_{{\cal I}_{\rm agg}^ {\rm UAV2UE}}\!\Big(\!{{s_l(x)}}\!\Big), \\
\end{aligned}
$}\label{eq proof pluav down}
\end{equation} 
\noindent where ($a$) follows from the definition of Gamma distribution, $F_G(g)=\frac{\Gamma_l(m,mg)}{\Gamma(m)}$, $\Gamma_l(m,mg)=\int_{0}^{mg}t^{m-1}e^{-t}dt$\blue{,} ($b$) uses the approximation of Gamma distribution,  $\frac{\Gamma_l(m,mg)}{\Gamma(m)}<(1-\exp(-\beta_2 mg))^m$, $\beta_2 = (m!)^{\frac{-1}{m}}$\blue{,} ($c$) is obtained by letting $\mu_l(x) = \frac{\beta_lm_l\tau x^{\alpha _{l}}}{{p_{u}}\eta_l(\frac{c}{4\pi f_{u}})^{\alpha _{l}}}$, $\beta_l=({m_l!})^{-1/m_l}$\blue{,} ($d$) uses the binomial theorem\blue{, and} (e) is letting $s_l(x) = k_l\mu_l(x)$. The derivation of $P_{nluav,i}^{D}(x)$ is similar to \eqref{eq proof pluav down}, and is therefore omitted here. Based on the above derivation, \eqref{down cp uav} can be obtained.


\par\noindent

The Laplace transform of the aggregate interference, $\mathcal{L}_{{\cal I}_{\rm agg}^ {\rm UAV2UE}}\big({{s_l(x)}}\big)$, is shown below.
{\small
\begin{align}
&\mathcal{L}_{{\cal I}_{\rm agg}^ {\rm UAV2UE}}\big({{s_l(x)}}\big) \nonumber\\
& = \mathbb{E}_{{\cal I}_{\rm agg}^ {\rm UAV2UE}}\!\!\Big[{\exp({-{s_l(x)}}{{\cal I}_{\rm agg}^ {\rm UAV2UE}})}\Big]\nonumber\\
& \mathop  = \limits^{(a)} \mathbb{E}_{G_{\{l,n\},x_j}}\!\!\Big[\exp({\!-{s_l(x)}}(\!\sum\limits_{x_j\in \Phi_{\rm LUAV}\! /\!x_0} \!\!{p_{u}}\eta_l(\!\frac{c}{4\pi f_{u}}\!)^{\alpha _{l}}\!D_{l2ue,x_j}^{ \!-\! {\alpha _{l}}}\!\nonumber\\
& \quad \times{G_{l,x_j}}\!+\! \sum\limits_{x_j\in \Phi_{\rm NUAV}\! /\!x_0}{p_{u}}\eta_n(\frac{c}{4\pi f_{u}})^{\alpha_{n}}D_{n2ue,x_j}^{ - {\alpha_{n}}}\riotj{G_{n, x_j}}))\Big]\nonumber\\
& =\mathbb{E}_{G_{l,x_j}}\!\!\Big[\!\exp({\!-\!{s_l(x)}}\!\!\sum\limits_{x_j\in \Phi_{\rm LUAV}\! /\!x_0} \!{p_{u}}\eta_l(\!\frac{c}{4\pi f_{u}}\!)^{\!\alpha _{l}}\!D_{l2ue,x_j}^{ \!- \!{\alpha _{l}}}\!{G_{l,x_j}})\!\Big]\nonumber\\
&\quad\times\!\! \mathbb{E}_{G_{n,x_j}}\!\!\Big[\!\exp({\!-\!{s_l(x)}}\!\!\!\sum\limits_{x_j\in \Phi_{\rm NUAV}\! /\!x_0}\!\!{p_{u}}\eta_n\!(\!\frac{c}{4\pi f_{u}}\!)^{\!\alpha_{n}}\!\!D_{n2ue,x_j}^{\! - \!{\alpha_{n}}}\!{G_{n,x_j}}\!)\!\Big]\nonumber\\
&\mathop  = \limits^{(b)} \!\prod\limits_{x_j \in \Phi_{\rm LUAV}\! /\!x_0}\!{\mathbb{E}_{G_{l,x_j}}\!\!\Big[\!\exp({\!-{s_l(x)}}\Xi_lD_{l2ue,x_j}^{ \!- \!{\alpha _{l}}}\!{G_{l,x_j}}\!)\!\Big]} \nonumber\\
& \quad\times \!\!\prod\limits_{x_j\in \Phi_{\rm NUAV}\! /\!x_0}\! {\mathbb{E}_{G_{n,x_j}}\!\!\Big[\!\exp({\!-{s_l(x)}}\Xi_nD_{n2ue,x_j}^{ \!- \!{\alpha_{n}}}\!{G_{n,x_j}}}\!)\!\Big]\nonumber\\
& \mathop  = \limits^{(c)} \prod\limits_{x_j \in \Phi_{\rm LUAV}\! /\!x_0} \Big(\frac{m_l}{m_l+{s_l(x)}\Xi_lD_{l2ue,x_j}^{ - {\alpha _{l}}}}\Big)^{m_l}\nonumber\\
&\quad\times \prod\limits_{x_j\in \Phi_{\rm NUAV}\! /\!x_0}\Big(\frac{m_n}{m_n+{s_l(x)\Xi_nD_{n2ue,x_j}^{ - {\alpha_{n}}}}} \Big)^{m_n},
\end{align}}
\noindent where ($a$) follows from \eqref{Iuav2mu}, ($b$) follows from the independence of the small-scale fading and defines $\Xi_l={p_{u}}\eta_l(\!\frac{c}{4\pi f_{u}}\!)^{\alpha _{l}}$, $\Xi_n=\riotj{p_u}\eta_n(\!\frac{c}{4\pi f_{u}}\!)^{\alpha_{n}}$, and \riotj{($c$) is derived by using the moment generating function of Gamma distribution and \cite{alzenad2019coverage}. Using the PGFL of the PPP, we obtain the final expression in \eqref{UAV downlink laplace}. These steps convert the product over randomly distributed interfering UAVs into an exponential integral over the spatial domain, and make the interference term analytically tractable. }
 
\section{Proof of Lemma \ref{lemma CP HAP}}\label{proof HAP downlink CP}
The downlink coverage probability of the $h_i$ tier offloadable HAP is the probability that $\mathrm{SNR}_h^D$ is greater than the threshold $\tau$ for the typical UE with task $\mathcal{T}_i$. \riotj{We can calculate the downlink coverage probability of HAP $P_{{hap},i}^{D}$ as follows.}
\begin{align}
P_{{hap},i}^{D}&= \mathbb{P}(\mathrm{SNR}_{h}^D>\tau  | \mathrm{UE\ with\ task\  {\cal T}_i})\nonumber\\
&=\mathbb{P}\Big(\frac{{p_{h}} (\frac{c}{4\pi f_{h}})^{\alpha_{h}}R_{h2ue}^{ - {\alpha_{h}}}{{|G_{h}|^2}}}{\sigma_m^2}\!\!>\!\!\tau  | \mathrm{UE\ with\ task\ {\cal T}_i}\Big)\nonumber\\
&=\mathbb{E}_{|G_{h}|^2, R_{h2ue}}\Big[\mathbb{P}\big({|G_{h}|^2}>\frac{\tau \sigma_m^2}{{p_{h}} (\frac{c}{4\pi f_{h}})^{\alpha_{h}}R_{h2ue}^{ - {\alpha_{h}}}}\big)\Big]\nonumber\\
&\mathop  = \limits^{(a)} \mathbb{E}_{R_{h2ue}}\Big[1-F_{|G_{h}|^2}(s_{hap}R_{h2ue}^{\alpha_{h}})  \Big] \nonumber\\
&\mathop \thickapprox \limits^{(b)} \mathbb{E}_{R_{h2ue}}\Big[1-(1-\exp(-\frac{\mu_{s,h}s_{hap}R_{h2ue}^{\alpha_{h}}}{\beta_{s,hap}}))^{\alpha_{s, h}}\Big]\nonumber\\
& =\!\! \int_{a_{h}}^{\infty} \!\!(\!1\!-\!(1\!-\!\exp(-\frac{\mu_{s,h}s_{hap}r^{\alpha_{h}}}{\beta_{s,hap}}))^{\alpha_{s, h}})f_{R_{h2ue}}(r) \mathrm{d}r\nonumber\\
& = \!\!\int_{a_{h}}^{\infty} \!(1\!-\!(1\!-\!\exp(\!-\frac{\mu_{s,h}s_{hap}r^{\alpha_{h}}}{\beta_{s,hap}}))^{\alpha_{s, h}})2{\lambda _{ hap,i}}\pi r \nonumber\\
&\quad\times\!{\exp {(\! { - {\lambda _{ hap,i}}\pi(r^2-a_{h}^2)} )}}  \mathrm{d}r\nonumber\\      
& \mathop  = \limits^{(c)} \!\!\int_{a_{h}}^{\infty}\!\! \Big[ \!\sum_{j=1}^{\alpha_{s,h}}{\tbinom{\alpha_{s,h}}{j}}(-1)^{(j+1)}\exp(\!-\frac{j\mu_{s,h}s_{hap}r^{\alpha_{h}}}{\beta_{s,hap}}))\Big]\nonumber\\
&\quad\times\!2\pi{\lambda_{hap}} r {\exp {( { - {\lambda _{ hap,i}}\pi(r^2-a_{h}^2)} )}}\mathrm{d}r,
\end{align}
where ($a$) is letting $s_{hap}=\frac{\tau \sigma_m^2}{{p_{h}} (\frac{c}{4\pi f_{h}})^{\alpha_{h}}}$, ($b$) is obtained by the approximation of $|G_{h}|^2 \sim \mathrm{SR} (\Omega_{h},b_{h},m_{h})$ as shown in \eqref{SR 1} and \eqref{SR 2}, ${\alpha _{s,h}} = \frac{{m_{h}{{\left( {2{b_{h}} + \Omega_{h} } \right)}^2}}}{{4m_{h}b_{h}^2 + 4m_{h}{b_{h}}\Omega_{h}  + {\Omega_{h} ^2}}}$, ${\beta _{s,h}} = \frac{{4m_{h}b_{h}^2 + 4m{b_{h}}\Omega_{h}  + {\Omega_{h} ^2}}}{{m_{h}\left( {2{b_{h}} + \Omega_{h} } \right)}}$, $\mu_{s,h}=(\alpha_{s,h}!)^{(-\frac{1}{\alpha_{s,h}})}$, and ($c$) is obtained by the binomial theorem.

\vspace{-2pt} 
\section{Proof of Lemma \ref{lemma downlink CP SAT}}\label{proof lemma downlink CP SAT}
\begin{figure}[h]
    \centering
    \includegraphics[width=0.5\linewidth]{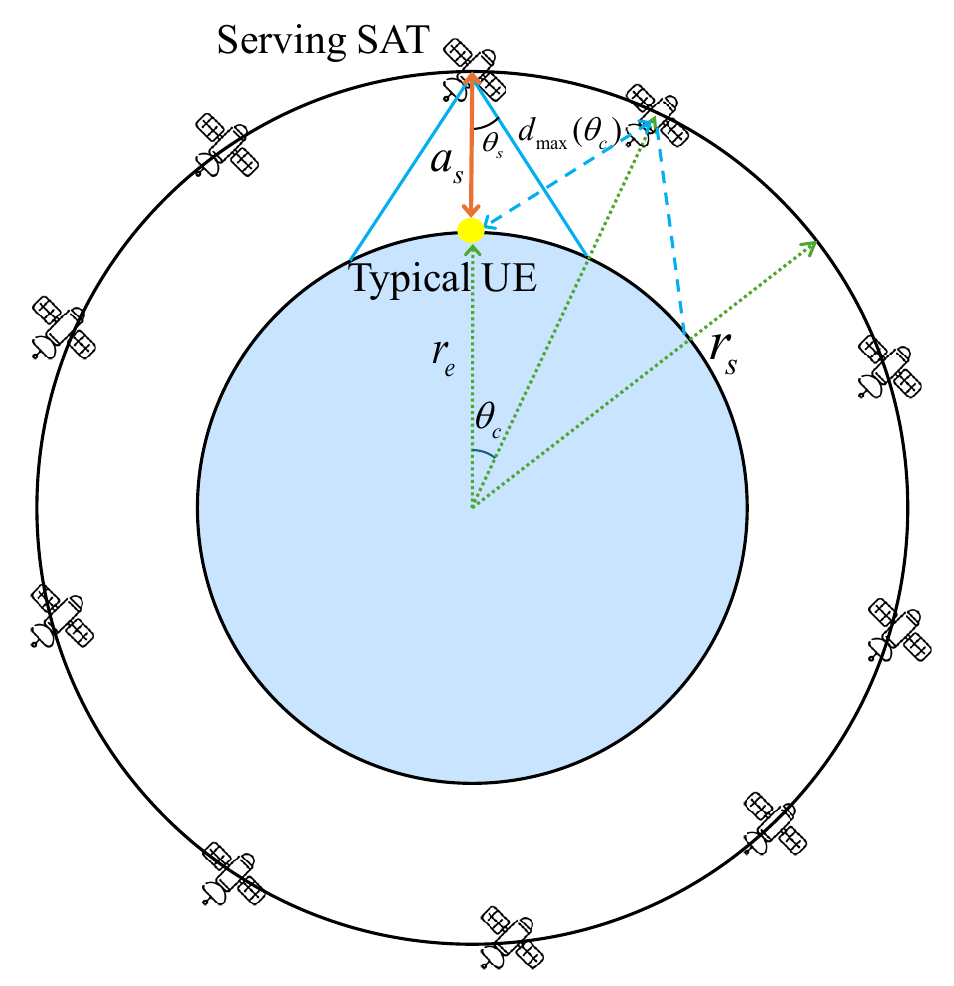}
    \caption{SAT downlink geometry diagram.}
    \label{SAT downlink figure}
\end{figure}

The downlink coverage probability of the $s_i$ tier offloadable SAT is the probability that $\mathrm{SNR}_s^D$ is greater than the threshold $\tau$ for the typical UE with task $\mathcal{T}_i$. We can calculate the downlink coverage probability of SAT $P_{{sat},i}^{D}$ as follows. 
\begin{align}
&P_{{sat},i}^{D}\nonumber\\
&=\mathbb{P}(\mathrm{SNR}_s^D>\tau | \mathrm{UE\ with\ task\ {\cal T}_i})\nonumber\\
&= \mathbb{P}(\frac{p_{s}{L_{u}(R_{s2ue})}{|{{G_{s}}} |^2}}{\sigma_m^2}>\tau| \mathrm{UE\ with\ task\ {\cal T}_i})\nonumber\\
&=\mathbb{P}({|{{G_{s}}} |^2}> \frac{\tau{\sigma_m^2}{R_{s2ue}^2}}{p_{s}{( {\frac{c}{{4\pi {f_s}}}} )^{2}}}| \mathrm{UE\ with\ task\ {\cal T}_i})\nonumber\\
&\mathop  = \limits^{(a)}\mathbb{E}_{R_{s2ue}}[1-F_{|{{G_{s}}} |^2}(s_{sat}{R_{s2ue}^2})]\nonumber\\
&=\!\!\int_{a_s}^{d_{\max }(\theta_c)}\![1-F_{|{{G_{s}}} |^2}(s_{sat}{x}^2)]f_{R_{s2ue}}(x)\mathrm{d}x\nonumber\\
&\mathop \approx \limits^{(b)}\!\!\int_{a_s}^{d_{\max }(\theta_c)} [1-{(1 \!-\! {e^{ - \frac{{\mu_{s,s} s_{sat}{x^2}}}{\beta _{s,s}}}})^{\alpha _{s,s}}}]\nonumber\\
&\times\!\!\frac{x{N_{s,i}}}{{\pi {r_e}{r_s}}{\sqrt {1 \!-\! {(\! {1 \!- \! \frac{x^2 - a_s^2}{2{r_e}{r_s}}})^2}} }}\!{[ {1\! \!-\! \!{\frac{1}{\pi }}\arccos{( {1\!\! -\!\!\frac{x^2\! -\! a_s^2}{2{r_e}{r_s}}}\! )}} ]\!^{{N_{s,i}}\! - \!1}}\mathrm{d}x\nonumber\\
&\mathop =\limits^{(c)} \!\!\int_{a_s}^{d_{\rm max}(\theta_c)}\!\Big[\!\sum\limits_{j=1}^{\alpha_{s,s}}\!\! \binom{\alpha_{s,s}}{j}\!(\!-\!1)^{j+1}\!\exp(-\frac{j\mu_{s,s}s_{sat}x^2}{\beta_{s,s}})\Big]\nonumber\\ 
&\times\!\! \frac{x{N_{s,i}}}{{\pi {r_e}{r_s}}{\sqrt {1 \!-\! {(\! {1 \!- \! \frac{x^2 - a_s^2}{2{r_e}{r_s}}})^2}} }}\!{[ {1\! \!-\! \!{\frac{1}{\pi }}\arccos{( {1\!\! -\!\!\frac{x^2\! -\! a_s^2}{2{r_e}{r_s}}}\! )}} ]\!^{{N_{s,i}}\! - \!1}}\mathrm{d}x,\nonumber
\end{align}
where $d_{max}(\theta_c)=\sqrt{r_e^2+r_s^2-2r_er_s\cos\theta_c}$ according to the geometrical relationship in Fig. \ref{SAT downlink figure}, ($a$) is letting $s_{sat}=\frac{\tau{\sigma_m^2}}{p_{s}{( {\frac{c}{{4\pi {f_s}}}} )^{2}}}$, ($b$) is obtained by the approximation of SR fading $|G_{s}|^2 \sim \mathrm{SR} (\Omega_{s},b_{s},m_{s})$ as shown in \eqref{SR 1} and \eqref{SR 2}, ${\alpha _{s,s}} = \frac{{m_{s}{{\left( {2{b_{s}} + \Omega_{s} } \right)}^2}}}{{4m_{s}b_{s}^2 + 4m_{s}{b_{s}}\Omega_{s}  + {\Omega_{s} ^2}}}$, ${\beta _{s,s}} = \frac{{4m_{s}b_{s}^2 + 4m{b_{s}}\Omega_{s}  + {\Omega_{s} ^2}}}{{m_{s}\left( {2{b_{s}} + \Omega_{s} } \right)}}$, $\mu_{s,s}=(\alpha_{s,s}!)^{(-\frac{1}{\alpha_{s,s}})}$\blue{, and} ($c$) is obtained using the binomial theorem.

\section{Proof of Lemma \ref{lemma AP}}\label{proof lemma AP}
\riotj{Based on the association strategy, the association probability represents the probability that a UE with task $\mathcal{T}_i$ is associated with a specific edge tier. To obtain $\mathcal{A}_{s_i}$, $\mathcal{A}_{h_i}$, and $\mathcal{A}_{u_i}$, we compare the biased average received powers from the $s_i$ tier SAT, $h_i$ tier HAP, and $u_i$ tier UAV, and convert these comparisons into the corresponding distance conditions. Using the auxiliary variables defined in \eqref{Q_LU}, \eqref{Q_NU}, \eqref{Q_H}, and \eqref{Q_S}, the association probabilities are derived as follows.}

${\cal A}_{s_i}$ is the association probability that a UE with task $\mathcal{T}_i$ associates with the $s_i$ tier SATs, as shown in \eqref{proof A_si}.
\begin{figure*}
{\small
\begin{IEEEeqnarray}{RL}\label{proof A_si}
&{{\cal A}_{s_i}} \!=\! \chi_{u}\mathbb{P}(\!{R_{h2ue}}\!\! >\!\! {Q_{\rm S, H}}R_{s2ue}^{\frac{2}{{{\alpha _{h}}}}} \!)\!\Big[\!\mathbbm{1}(\!\mathrm{NLoS}\!)\mathbb{P}(\!{R_{n2ue}}\!\! >\!\! {Q_{\rm S, NU}}R_{s2ue}^{\frac{2}{{{\alpha_{n}}}}} )\!\!+\!\!\mathbbm{1}(\mathrm{LoS})\mathbb{P}(\!{R_{l2ue}}\!\! >\!\!{Q_{\rm S,LU}}R_{s2ue}^{\frac{2}{{{\alpha _{l}}}}} \!)\!\Big]\!\!+\!\!(1\!\!-\!\!\chi_{u})\mathbb{P}(\!{R_{h2ue}}\!\! >\!\! {Q_{\rm S, H}}R_{s2ue}^{\frac{2}{{{\alpha _{h}}}}}\! ) \nonumber\\
& = \!\chi_{u}\!\!\!\int_{a_s}^{d_{max}(\theta_c)} \!\!{(1\! \!-\!\! {F_{R_{h2ue}}}({Q_{\rm S, H}}{x^{\frac{2}{{{\alpha _{h}}}}}}))}\!\Big[\!\mathbbm{1}(\mathrm{NLoS})  (1\! -\!{F_{R_{u2ue}}}({Q_{\rm S, NU}}{x^{\frac{2}{{{\alpha_{n}}}}}}))\!\!+\!\!\mathbbm{1}(\mathrm{LoS}) (\!1 \!\!-\!\! {F_{R_{u2ue}}}\!\!(\!{Q_{\rm S,LU}}{x^{\frac{2}{{{\alpha _{l}}}}}}))\! \Big]\!\nonumber\\
&\quad\times\!\!{f_{R_{s2ue}}}(x){\rm d}x\! +\!(1\!\!-\!\!\chi_{u})\!\int_{a_s}^{d_{max}(\theta_c)} \!\!{(1 \!\!-\!\! {F_{R_{h2ue}}}({Q_{\rm S, H}}{x^{\frac{2}{{{\alpha _{h}}}}}}))}{f_{R_{s2ue}}}(x){\rm d}x\nonumber\\
&=\chi_{u}\!\!\int_{{a_s}}^{{d_{max}(\theta_c)}} \Big(\mathbbm{1}({a_{h} \le { Q_{\rm S,H}}{x^{\frac{2}{{{\alpha_{h}}}}}} })\exp(\!-\!\lambda _{hapq,i}\pi(({ Q_{\rm S,H}}{x^{\frac{2}{{{\alpha_{h}}}}}})^2\!\!-\!a_{h}^2))\!+\!\!\mathbbm{1}( { Q_{\rm S,H}}{x^{\frac{2}{{{\alpha_{h}}}}}}\!\!<\!\! a_{h})\!\Big)\!\!\times\nonumber\\
& \Big[\!(1\!\!-\!\!\frac{1}{{1 \!+\!{ e_1}\exp ( { \!-{ e_2}(\frac{{180}}{\pi }{{\tan }^{ \!-\! 1}}(\frac{a_{u}}{\sqrt{({ Q_{\rm S,NU}}{x^{\frac{2}{{{\alpha_{n}}}}}})^2\!-{a_{u}^2}}}) \!\!-\!{ e_1})} )}}) \!\Big((1\!\!-\!\!{\frac{{ ({{({Q_{\rm S, NU}}{x^{\frac{2}{{{\alpha_{n}}}}}})^2}}\! \!-\! a_{u}^2)}}{{ {{\cal R}^2}}}})\mathbbm{1}({a_{u}} \!<\! {Q_{\rm S, NU}}{x^{\frac{2}{\alpha_{n}}}}\! \le \!\!\sqrt {{{\cal R}^2}\! +\! a_{u}^2} )\!+\!\!\mathbbm{1}({Q_{\rm S, NU}}{x^{\frac{2}{\alpha_{n}}}}\!\! \le\!\! {a_{u}})\!\Big)\nonumber\\
&  \!+\! \frac{1}{{1 +{ e_1}\exp ( { \!-{ e_2}(\frac{{180}}{\pi }{{\tan }^{ \!\!-\! 1}}(\frac{a_{u}}{\sqrt{({ Q_{\rm S,LU}}{x^{\frac{2}{{{\alpha _{l}}}}}})^2\!-\!{a_{u}^2}}}) \!\!-\! { e_1})})}} \Big((1\!\!-\!\!\frac{{({{({Q_{\rm S,LU}}{x^{\frac{2}{{{\alpha _{l}}}}}})^2}}\! \!-\! a_{u}^2)}}{{{{\cal R}^2}}})\mathbbm{1}({a_{u}} \!<\!{Q_{\rm S,LU}}{x^{\frac{2}{\alpha _{l}}}} \le \sqrt {{{\cal R}^2} + a_{u}^2} )\!+\!\mathbbm{1}({Q_{\rm S,LU}}{x^{\frac{2}{\alpha _{l}}}} \le {a_{u}} )\!\Big)\!\Big]\nonumber\\
& \times\!\frac{{x{N_{sq,i}}}}{{\pi {r_e}{r_s}\sqrt {1\! \!-\!\! {{(1\! \!-\!\! \frac{{{x^2} \!- a_s^2}}{{2{r_e}{r_s}}})}^2}} }}{[1\!\!-\!\!\frac{1}{\pi }\arccos (1\!-\! \frac{{{x^2} \!\!-\!a_s^2}}{{2{r_e}{r_s}}})]^{{N_{sq,i}}\!-\!1}}{\rm d}x+(1\!\!-\!\!\chi_{u})\!\int_{{a_s}}^{{d_{max}(\theta_c)}} \Big(\mathbbm{1}({a_{h} \le { Q_{\rm S,H}}{x^{\frac{2}{{{\alpha_{h}}}}}} })\exp(\!-\!\lambda _{hapq,i}\pi(({ Q_{\rm S,H}}{x^{\frac{2}{{{\alpha_{h}}}}}})^2\!\!-\!a_{h}^2))\nonumber\\
& +\mathbbm{1}( { Q_{\rm S,H}}{x^{\frac{2}{{{\alpha_{h}}}}}}\le a_{h})\Big)\frac{{x{N_{sq,i}}}}{{\pi {r_e}{r_s}\sqrt {1\! \!-\!\! {{(1\! \!-\!\! \frac{{{x^2} \!-a_s^2}}{{2{r_e}{r_s}}})}^2}} }}{[1\! \!-\! \frac{1}{\pi }\arccos (1\!\!-\! \frac{{{x^2}\! \!-\!a_s^2}}{{2{r_e}{r_s}}})]^{{N_{sq,i}}\!-\!1}}{\rm d}x.
\end{IEEEeqnarray}}
\hrulefill
\end{figure*}

${\cal A}_{h_i}$ is the association probability that a UE with task $\mathcal{T}_i$ associates with the $h_i$ tier HAPs, as shown in \eqref{proof Ah_i}.
\begin{figure*}
{\small
\begin{IEEEeqnarray}{RL}\label{proof Ah_i}
&{{\cal A}_{h_i}} =\!
\chi_{u}\!\Big[\mathbbm{1}(\mathrm{NLoS})\mathbb{P}(R_{n2ue}\!\!>\!Q_{\rm H,NU}R_{h2ue}^{\frac{\alpha_{h}}{\alpha_{n}}} )\!\!+\!\!\mathbbm{1}(\mathrm{LoS})\mathbb{P}(R_{l2ue}\!\!>\!Q_{\rm H,LU}R_{h2ue}^{\frac{\alpha_{h}}{\alpha_{l}}} )\Big]\!\mathbb{P}(R_{s2ue}\!\!>\!Q_{\rm H,S}R_{h2ue}^{\frac{\alpha_{h}}{2}} )\!\!+\!\!(1\!-\!\chi_{u})\mathbb{P}(R_{s2ue}\!\!>\!Q_{\rm H,S}R_{h2ue}^{\frac{\alpha_{h}}{2}} )\nonumber\\
&=\!\chi_{u}\!\!\!\int_{a_{h}}^\infty\!\!\Big[\!\mathbbm{1}(\mathrm{NLoS})( 1\!\!-\!\!F_{R_{u2ue}}(Q_{\rm H,NU}x^{\frac{\alpha_{h}}{\alpha_{n}}}))\!\!+\!\!\mathbbm{1}(\mathrm{LoS})( 1\!\!-\!\!F_{R_{u2ue}}(Q_{\rm H,LU}x^{\frac{\alpha_{h}}{\alpha_{l}}\!})\!)\!\Big]\!(\! 1\!\!-\!\!F_{R_{s2ue}}\!(Q_{\rm H,S}x^{\frac{\alpha_{h}}{2}}\!)){f_{R_{h2ue}}(x)}{\rm d}x\nonumber\\
& \quad+(1-\chi_{u})\int_{a_{h}}^\infty( 1\!\!-\!\!F_{R_{s2ue}}(Q_{\rm H,S}x^{\frac{\alpha_{h}}{2}})){f_{R_{h2ue}}(x)}{\rm d}x\nonumber\\
&=\!\chi_{u}\!\!\!\int_{a_{h}}^\infty\!\Big[\!(1\!\!-\!\frac{1}{{1\! +\!{ e_1}\exp ( \!{ - { e_2}(\frac{{180}}{\pi }{{\tan }^{\! - \!1}}(\frac{a_{u}}{ \sqrt{{(Q_{\rm H,NU}x^{\frac{\alpha_{h}}{\alpha_{n}}})^2}\! -\! {a_{u}^2}}}) \!-\! { e_1})})}})\Big(\!(\!1\!\!-\!\frac{{ ({(Q_{\rm H,NU}x^{\frac{\alpha_{h}}{\alpha_{n}}})^2}\!\! -\! {a_{u}^2})}}{{ {{\cal R}^2}}}){\mathbbm{1}(a_{u}\!<\! Q_{\rm H,NU}x^{\frac{\alpha_{h}}{\alpha_{n}}} \!\le\! \sqrt {{{\cal R}^2}\! +\! a_{u}^2})}  \nonumber\\
&\quad+\!\!\mathbbm{1}(Q_{\rm H,NU}x^{\frac{\alpha_{h}}{\alpha_{n}}}\!\!\le\! a_{u}\!)\!\Big)\!\!+\!\!\frac{1}{{1 \!+\!{ e_1}\!\exp (\! { - { e_2}(\frac{{180}}{\pi }{{\tan }^{ \!- \!1}}(\!\frac{a_{u}}{\sqrt{{(Q_{\rm H,LU}x^{\frac{\alpha_{h}}{\alpha_{l}}})^2}\! -\! {a_{u}^2}}}) \!-\! { e_1})} )}} \!\Big(\!(1\!\!-\!\frac{{({(Q_{\rm H,LU}x^{\frac{\alpha_{h}}{\alpha_{l}}})^2}\! - \!{a_{u}^2})}}{{{{\cal R}^2}}})\nonumber\\
&\quad\times\!\! {\mathbbm{1}(a_{u}\!<\! Q_{\rm H,LU}x^{\frac{\alpha_{h}}{\alpha_{l}}}\! \le\! \sqrt {{{\cal R}^2} \!+\! a_{u}^2})} \!+\!\!\mathbbm{1}(Q_{\rm H,LU}x^{\frac{\alpha_{h}}{\alpha_{l}}}\!\le\! a_{u})\Big)\Big]\!\!\Big[\mathbbm{1}({Q_{\rm H,S}}x^{\frac{\alpha _{h}}{2}}\!\le\!{a_s})\!+\!\!\mathbbm{1}({a_s}\!<\!{Q_{\rm H,S}}x^{\frac{\alpha _{h}}{2}}\!\le\! {d_{max}{\theta _c})})\nonumber\\
&\quad\times\!\! {(1\! - \!\frac{1}{\pi}\!\arccos {( {1\! - \! \frac{(Q_{{\rm{H}},{\rm{S}}}x^{\frac{\alpha _{h}}{2}})^2 \! - \! a_{s}^2}{{2{r_e}({r_e\!+\!a_{s}})}}} )} )^{ {N_{sq,i}}}}\!\!+\!\!\mathbbm{1}(d_{max}(\theta_c) \!<\! {{Q_{\rm H,S}}x^{\frac{\alpha _{h}}{2}}})(1\!\!-\!\!\frac{1}{\pi }\arccos( {\frac{r_e}{r_e\!+\!a_s} } ))^{ {N_{sq,i}}}\Big]\nonumber\\
&\quad\times2{\lambda_{hapq,i}}\pi x {\exp {( \!{ -\! {\lambda_{hapq,i}}\pi(x^2\!-\!a_{h}^2)} )}} {\rm d}x\nonumber\\
&\quad+\!(1\!-\!\chi_{u})\!\!\int_{a_{h}}^\infty\!\Big[\mathbbm{1}({Q_{\rm H,S}}x^{\frac{\alpha _{h}}{2}}\!\le\!{a_s})\!+\!\!\mathbbm{1}({a_s}\!<\!{Q_{\rm H,S}}x^{\frac{\alpha _{h}}{2}}\!\le\!{d_{max}(\theta_c)}){(1\! - \!\frac{1}{\pi}\arccos {( {1\! - \! \frac{(Q_{{\rm{H}},{\rm{S}}}x^{\frac{\alpha _{h}}{2}})^2 \! - \! a_{s}^2}{{2{r_e}({r_e+a_{s}})}}} )} )^{ {N_{sq,i}}}}\nonumber\\
&\quad+\!\mathbbm{1}(d_{max}(\theta_c) \!<\! {{Q_{\rm H,S}}x^{\frac{\alpha _{h}}{2}}})(1-\frac{1}{\pi }\arccos( {\frac{r_e}{r_e+a_s} } ))^{ {N_{sq,i}}}\Big]2{\lambda_{hapq,i}}\pi x {\exp {( { - {\lambda_{hapq,i}}\pi(x^2-a_{h}^2)} )}} {\rm d}x.
\end{IEEEeqnarray}}
\hrulefill
\end{figure*}

${\cal A}_{u_i}$ is the association probability that a UE with task $\mathcal{T}_i$ associates with the $u_i$ tier UAVs. Given that the UAV has two scenarios, namely LoS UAV and NLOS UAV, we derive $\mathcal{A}_{u_i}$ by separately solving for $\mathcal{A}_{{luav}_i}$ and $\mathcal{A}_{{nuav}_i}$, shown in \eqref{proof a_luavi} and \eqref{proof a_nuavi}.

\begin{equation}
    {\cal A}_{u_i} =  {\cal A}_{{lauv}_i}+{\cal A}_{{nuav}_i}.
\end{equation}
\begin{figure*}
{\small
\begin{IEEEeqnarray}{RL}\label{proof a_luavi}
&{\cal A}_{luav_i}=\chi_{u}\mathbbm{1}(\mathrm{LoS})\mathbb{P}(R_{h}\!>\!Q_{\rm LU,H}R_{l2ue}^{\frac{\alpha_{l}}{\alpha_{h}}} )\mathbb{P}(R_{s2ue}\!>\!Q_{\rm LU,S}R_{l2ue}^{\frac{\alpha_{l}}{2}} )\nonumber\\
&=\!\chi_{u}\!\!\!\int_{a_{u}}^{\sqrt{{\cal R}^2\!+\!a_{u}^2}} \mathbbm{1}(\mathrm{LoS})(1\!-\!f_{R_{h2ue}}(Q_{\rm LU,H}x^{\frac{\alpha_{l}}{\alpha_{h}}}))(1\!-\!F_{R_{s2ue}}(Q_{\rm LU,S}x^{\frac{\alpha_{l}}{2}}))f
_{R_{u2ue}}(x){\rm d}x\nonumber\\
&=\!\chi_{u}\!\!\!\int_{a_{u}}^{\sqrt{{\cal R}^2\!+\!a_{u}^2}}\!\frac{1}{{1 \!+\!{ e_1}\exp \left( \!{ - { e_2}(\frac{{180}}{\pi }{{\tan }^{ - 1}}(\frac{a_{u}}{\sqrt{x^2\!-\!a_{u}^2}}) \!-\! { e_1})} \right)}}[\mathbbm{1}({a_{h}\!\!<\!\!({Q_{\rm LU,H}}x^{\frac{\alpha _{l}}{\alpha _{h}}}})) {\exp {( { \!- {\lambda _{ hapq,i}}\pi(({Q_{\rm LU,H}}x^{\frac{\alpha _{l}}{\alpha _{h}}})^2\!-\!a_{h}^2)} )}}\! \nonumber\\
&\quad+\!\mathbbm{1}({Q_{\rm LU,H}}x^{\frac{\alpha _{l}}{\alpha _{h}}}\!\le\! a_{h})]\!\Big[\mathbbm{1}(Q_{\rm LU,S}x^{\frac{\alpha_{l}}{2}}\!\le\! a_s)\!+\!\mathbbm{1}(a_s\!<\! Q_{\rm LU,S}x^{\frac{\alpha_{l}}{2}}\le d_{max}(\theta_c)){(1\! \!-\! \!\frac{1}{\pi}\arccos {( {1\! \!-\! \! \frac{(Q_{{\rm{LU}},{\rm{S}}}x^{\frac{\alpha _{l}}{2}})^2 \! \!-\! \! a_{s}^2}{{2{r_e}({r_e\!+\!a_{s}})}}} )} )^{ {N_{sq,i}}}}\nonumber\\
&\quad\!+\!\mathbbm{1}(d_{max}(\theta_c)\!<\! Q_{\rm LU,S}x^{\frac{\alpha_{l}}{2}})(1\!-\!\frac{1}{\pi }\arccos( {\frac{r_e}{r_e\!+\!a_s} } ))^{ {N_{sq,i}}}\Big] \frac{{2x}}{{{\cal R}^2}}{\rm d}x,
\end{IEEEeqnarray}}
\hrulefill
\end{figure*}

\begin{figure*}
{\small
\begin{IEEEeqnarray}{RL}\label{proof a_nuavi}
&{\cal A}_{nuav_i}=\!\chi_{u}\mathbbm{1}(\mathrm{NLoS})\mathbb{P}(R_{h}>Q_{\rm NU,H}R_{n2ue}^{\frac{\alpha_{n}}{\alpha_{h}}} )\mathbb{P}(R_{s2ue}>Q_{\rm NU,S}R_{n2ue}^{\frac{\alpha_{n}}{2}} )\nonumber\\
&=\! \chi_{u}\!\!\!\int_{a_{u}}^{\sqrt{{a_{u}^2}\!+\!{\cal R}^2}}\!\mathbbm{1}(\mathrm{NLoS}) (1\!\!-\!\!f_{R_{h2ue}}(Q_{\rm NU,H}x^{\frac{\alpha_{n}}{\alpha_{h}}})) (1\!\!-\!\!F_{R_{s2ue}}(Q_{\rm NU,S}x^{\frac{\alpha_{n}}{2}}))f _{R_{u2ue}}(x){\rm d}x\nonumber\\
&=\!\chi_{u}\!\!\!\int_{a_{u}}^{\sqrt {{{\cal R}^2} + a_{u}^2}} (1\!-\!\frac{1}{{1\!\! +\!\!{ e_1}\exp ( {\! - { e_2}(\frac{{180}}{\pi }{{\tan }^{ - 1}}(\frac{a_{u}}{\sqrt{x^2-a_{u}^2}}) \!-\! { e_1})} )}})\Big[\mathbbm{1}({a_{h}\!<\!Q_{\rm NU,H}x^{\frac{\alpha_{n}}{\alpha_{h}}}})\exp(-\lambda_{hapq,i}\pi((Q_{\rm NU,H}x^{\frac{\alpha_{n}}{\alpha_{h}}})^2-a_{h}^2))\nonumber\\
&\quad+\!\mathbbm{1}(Q_{\rm NU,H}x^{\frac{\alpha_{n}}{\alpha_{h}}} \!\le \!a_{h})\Big]\!\Big[\mathbbm{1}(Q_{\rm NU,S}x^{\frac{\alpha_{n}}{2}} \!\le\! {a_s})\!+\!\mathbbm{1}({a_s}<{Q_{\rm NU,S}x^{\frac{\alpha_{n}}{2}}}\! \le \!{d_{max}(\theta_c)} ){(1\! - \!\frac{1}{\pi}\arccos {( {1\! - \! \frac{(Q_{{\rm{NU}},{\rm{S}}}x^{\frac{\alpha_{n}}{2}})^2 \! - \! a_{s}^2}{{2{r_e}({r_e+a_{s}})}}} )} )^{{N_{sq,i}}}} \nonumber\\
&\quad + \!\mathbbm{1}({{d_{max}(\theta_c)} \le {Q_{\rm NU,S}x^{\frac{\alpha_{n}}{2}}}}) (1-\frac{1}{\pi }\arccos( {\frac{r_e}{r_e+a_s} } ))^{{N_{sq,i}}} \Big]    \frac{{2x}}{{{{\cal R}^2}}}{\rm d}x.
\end{IEEEeqnarray}}
\hrulefill
\end{figure*}

\section{Proof of Lemma \ref{lemma uplink CP HAP}}\label{proof lemma HAP uplink CP}
\riotj{For the typical UE with task $\mathcal{T}_i$, we can derive the uplink coverage probability of the $h_i$ tier offloadable HAP as follows.}
\begin{equation}\label{eq. up HAP CP}
\scalebox{0.9}{$
\begin{split}
& P_{hap,i}^U = \mathbb{P}(\mathrm{SNR}_{h}^U>\tau| \mathrm{UE\ with\ task\ {\cal T}_i})\\
& = \mathbb{P}({|{{G_{h}}} |^2}>\frac{\tau{\sigma_{hap}^2}R_{ue2h}^{{\alpha_{h}}}}{{p_{ue}}(\frac{c}{4\pi f_{h}})^{\alpha_{h}}}| \mathrm{UE\ with\ task\ {\cal T}_i})\\
& \mathop  = \limits^{(a)} \mathbb{P}({|{{G_{h}}} |^2}>AR_{ue2h}^{{\alpha_{h}}}| \mathrm{UE\ with\ task\  {\cal T}_i})\\
& = \mathbb{E}_{R_{ue2h}}[1-F_{|{{G_{h}}} |^2}(AR_{ue2h}^{{\alpha_{h}}})]\\
& = \int_{a_{h}}^{\infty} [1-F_{|{{G_{h}}} |^2}(Ax^{{\alpha_{h}} })] {f_{{R_{ue2h}}}}(x)\mathrm{d}x\\
& = \int_{a_{h}}^{\infty} [1-F_{|{{G_{h}}} |^2}(Ax^{{\alpha_{h}} })] 2\pi\lambda_{hap,i}x\exp({-\lambda_{hap,i}\pi (x^2-a_{h}^2)})\mathrm{d}x\\
&\mathop  = \limits^{(b)}\int_{a_{h}}^{\infty}\!\!\Big[{1 \!-\!{{\big( {1 - \exp (\! - \frac{\mu_{s,h} A{x^{{\alpha_{h}} }}}{{\beta _{s,h}}})}\! \big)^{\!\alpha _{s,h}}}}}\!\Big]2\pi\lambda_{hap,i}x\\
&\quad\times\!\exp({-\lambda_{hap,i}\pi (x^2\!-\!a_{h}^2)})\mathrm{d}x\\
& \mathop  = \limits^{(c)}\!\!\! \int_{a_{h}}^{\infty}\Big[{1 \!-\! {\big(1 \!-\! \sum\limits_{j = 0}^{\alpha _{s,h}}\binom{\alpha _{s,h}}{j} (-1)^{j}\exp(-\frac{j\mu_{s,h} A{x^{{\alpha_{h}} }}}{{\beta _{s,h}}}\!) \big)}}\Big]2\pi\lambda_{hap,i}x\nonumber\\
\end{split}
$}
\end{equation}
\begin{equation}
\scalebox{0.95}{$
\begin{aligned}
&\quad\times\!\exp({-\lambda_{hap,i}\pi (x^2\!-\!a_{h}^2)})\mathrm{d}x\\
& =\! \int_{a_{h}}^{\infty}\!\!\Big[{ {\sum\limits_{j = 1}^{\alpha _{s,h}}\binom{\alpha _{s,h}}{j} (-1)^{j+1}\exp(-\frac{j\mu_{s,h} A{x^{{\alpha_{h}} }}}{{\beta _{s,h}}})}}\Big]2\pi\lambda_{hap,i}x\\
&\quad\times\!\exp({-\lambda_{hap,i}\pi (x^2-a_{h}^2)})\mathrm{d}x,
\end{aligned} 
$}
\end{equation}
\noindent where ($a$) is obtained by letting $A=\frac{\tau{\sigma_{hap}^2}}{{p_{ue}}(\frac{c}{4\pi f_{h}})^{\alpha_{h}}}$, ($b$) is obtained by the approximation of $|G_{h}|^2 \sim \mathrm{SR} (\Omega_{h},b_{h},m_{h})$ as shown in \eqref{SR 1} and \eqref{SR 2}, ${\alpha _{s,h}} = \frac{{m_{h}{{\left( {2{b_{h}} + \Omega_{h} } \right)}^2}}}{{4m_{h}b_{h}^2 + 4m_{h}{b_{h}}\Omega_{h}  + {\Omega_{h} ^2}}}$, ${\beta _{s,h}} = \frac{{4m_{h}b_{h}^2 + 4m{b_{h}}\Omega_{h}  + {\Omega_{h} ^2}}}{{m_{h}\left( {2{b_{h}} + \Omega_{h} } \right)}}$, $\mu_{s,h}=(\alpha_{s,h}!)^{(-\frac{1}{\alpha_{s,h}})}$, and ($c$) is obtained using the binomial theorem.

\bibliographystyle{ieeetr}
\bibliography{mybib}

\end{document}